\documentclass{article}

\IfFileExists{arxiv.sty}{\usepackage{arxiv}}{}

\usepackage[utf8]{inputenc} 

\usepackage[T1]{fontenc}    

\usepackage{hyperref}       

\usepackage{url}            

\usepackage{booktabs}       

\usepackage{tabularx}

\usepackage{array}
\usepackage{longtable}

\usepackage{amsfonts}       

\usepackage{amsmath}

\usepackage{nicefrac}       

\usepackage{microtype}      

\usepackage{lipsum}

\usepackage{graphicx}

\usepackage{float}

\graphicspath{ {./images/} }

\usepackage[backend=biber,style=numeric,sorting=none,maxbibnames=2,minbibnames=1,maxcitenames=2,mincitenames=1]{biblatex}

\title{Decoding Babbage's 1840 Punched Cards: A Computational Archaeology of the Analytical Engine}

\author{
 Enrico Zimuel \\
  University of Turin\\
  \texttt{enrico.zimuel@unito.it} \\
}

\begin{document}

\maketitle

\begin{abstract}

In September 1840, Charles Babbage visited Turin, Italy, on the occasion of the Second Congress of Italian Scientists, where he presented the principles of his Analytical Engine, an early design for a general-purpose programmable computing machine.

Among the materials associated with his visit is a collection of 28 punched cards, of which 26 are preserved at the Accademia delle Scienze di Torino and two at the Smithsonian Institution's National Museum of American History.

This study investigates the provenance, physical characteristics, and possible computational significance of these artifacts.

Through photographic documentation and analysis of their perforation patterns, we identify 22 arithmetic operation cards, three cards whose operations remain undetermined, one number card encoding the constant $\pi$ to 19 decimal places, and two blank cards.

The predominance of division operations, together with the presence of addition and subtraction instructions, motivates the investigation of possible numerical algorithms consistent with the collection.

Using an abductive reconstruction approach, we demonstrate that the aggregate operation counts are compatible with two implementations of a 12-term Gregory--Leibniz series, a split arctangent expansion, and a finite Wallis product evaluated using tabulated first differences. A paired-term implementation additionally reproduces the recorded card-number order under explicit assumptions. The Wallis product provides a particularly relevant comparison because it is explicitly discussed in Menabrea's 1842 memoir.

Although the absence of variable cards and an established original instruction sequence prevents a definitive identification of the intended computation, the proposed interpretations provide plausible computational reconstructions informed by the historical context of Babbage's visit.

The collection may represent one of the earliest surviving physical encodings of computational instructions intended for a general-purpose computer, offering valuable evidence concerning the origins of machine-readable programming.

\end{abstract}

\section{Introduction}

Charles Babbage (1791--1871) was a pioneer of computer science. His Analytical Engine (AE), conceived in the 1830s and refined over several decades, was an early design for a general-purpose programmable computing machine \cite{Babbage1982}. Unlike the Difference Engine, designed to produce numerical tables by finite differences, the AE distinguished between the processing mechanism (the mill) and the memory (the store). Its external punched-card control was inspired by the Jacquard loom \cite{aspray1990,Bromley1998}. The architecture envisaged iteration and conditional selection of operations; Ada Lovelace's 1843 notes also explored the possibility of operating on entities other than quantities when their relationships could be expressed formally \cite{Lovelace1843,Strawn2023}. The AE was not completed in Babbage's lifetime.

The Science Museum in London preserves Babbage's drawings and mathematical notations. Its BAB/L series contains 27 sets of notations, dated from 1836 to 15 August 1840; the archival count is not necessarily the number of distinct complete programs. Other early traces occur in BAB/F \cite{SMG_BABL}. In particular, BAB/L/001, dated 4 August 1837, documents the solution of two simultaneous linear equations and has been analysed by Rojas \cite{rojas2024first}. These manuscripts provide a historical model for representing arithmetic steps, variables and intermediate results.

This article examines a different kind of evidence: punched cards associated with Babbage's 1840 visit to Turin. Sterling previously drew attention to the collection, the number card bearing $\pi$, and the possibility that the artifacts represent an early machine-readable program \cite{sterling2017}. Our contribution is to investigate the relationship between the Turin and Smithsonian holdings, document the proposed decoding of individual arithmetic cards, and test several historically plausible computational reconstructions against the surviving evidence. We distinguish the identification of individual operations from the substantially more difficult identification of an original program.

\section{Babbage's punched cards in Turin}
\label{sec:headings}

Babbage visited Turin during the Second Congress of Italian Scientists, held from 15 to 30 September 1840 \cite{RiunioneScienziatiTorino1840}. Babbage's retrospective account describes several morning meetings at his temporary residence, attended by Giovanni Plana, Luigi Federico Menabrea, Ottaviano Fabrizio Mossotti, James MacCullagh and other scientists, during which he explained the AE and discussed its computational capabilities \cite{Babbage1864}. Menabrea subsequently published his account in 1842 \cite{Menabrea1842}. The meetings were associated with the congress; the precise circumstances of any formal congress presentation should be distinguished from these documented private discussions.

Before travelling to Turin, Babbage visited Lyon, a centre of Jacquard weaving \cite{Bulferetti1968}. The Jacquard mechanism used perforated cards to select threads in a predetermined weaving pattern. During this visit Babbage acquired a portrait of Jacquard, which he presented to Maria Theresa of Austria, wife of Charles Albert, King of Sardinia. We identified a portrait in the collection of the Castello di Agli\`e.\footnote{Italian cultural heritage catalogue, inventory record \url{https://catalogo.beniculturali.it/detail/HistoricOrArtisticProperty/0100410295}.}

\subsection{Provenance and distribution of the collection}

Babbage left materials associated with the AE at the Accademia delle Scienze di Torino, including correspondence, drawings and, according to the provenance reconstructed for this study, a set of 28 punched cards. Twenty-six cards are currently preserved in Turin. Our investigation associates the remaining two with a transfer involving Mario Giuseppe Losano around 1970, during his visit to Yale University \cite{Losano2023}. They are preserved at the Smithsonian Institution's National Museum of American History in Washington, DC.

The Smithsonian record nmah\_904252 credits the Accademia delle Scienze di Torino as donor, identifies Turin as the place of manufacture, and describes the dating as \emph{1840-style} \cite{SmithsonianTurinCards}. This supports the institutional relationship but does not independently establish the precise date of manufacture, the date and circumstances of transfer, or the original ordering of the cards. The reconstruction of the transfer rests on the evidence cited above; a comparison of the original Academy inventory and Smithsonian accession documentation would further strengthen it. A particularly relevant archival lead is the Science Museum's BAB/R/012, a list of notations and drawings taken to Turin in 1840 \cite{SMG_TurinList}; its catalogue identification alone does not establish that it records these cards.

\subsection{Material examination and identification}

\begin{figure}[H]

\centering


\setlength{\tabcolsep}{4pt}    

\renewcommand{\arraystretch}{1.0}  

\begin{tabular}{ccc} 
  \includegraphics[width=0.3\linewidth]{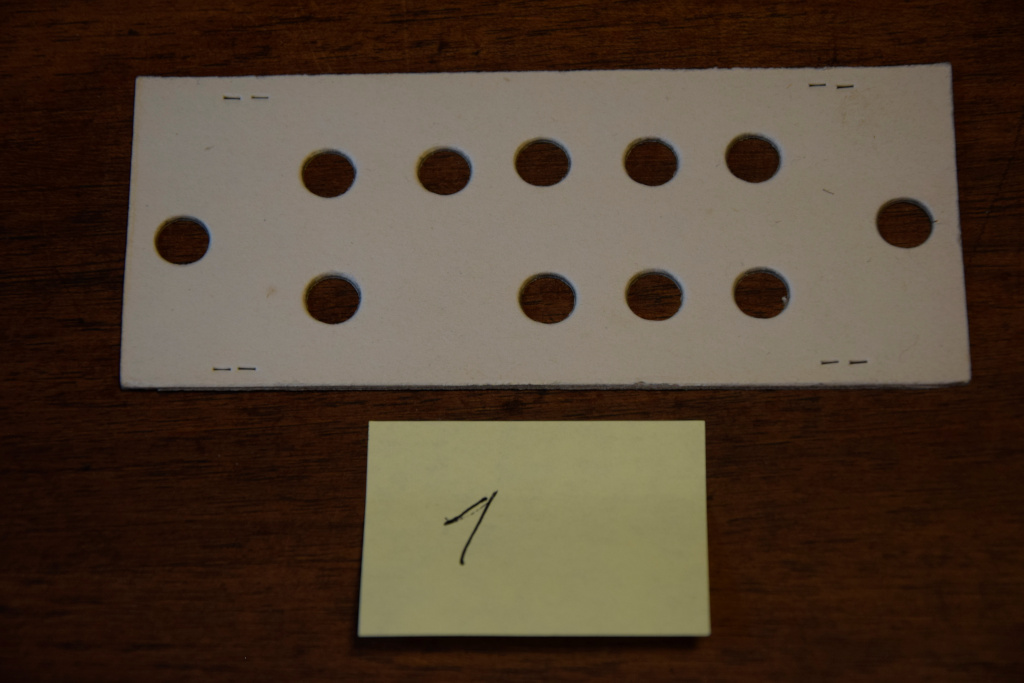} & \includegraphics[width=0.3\linewidth]{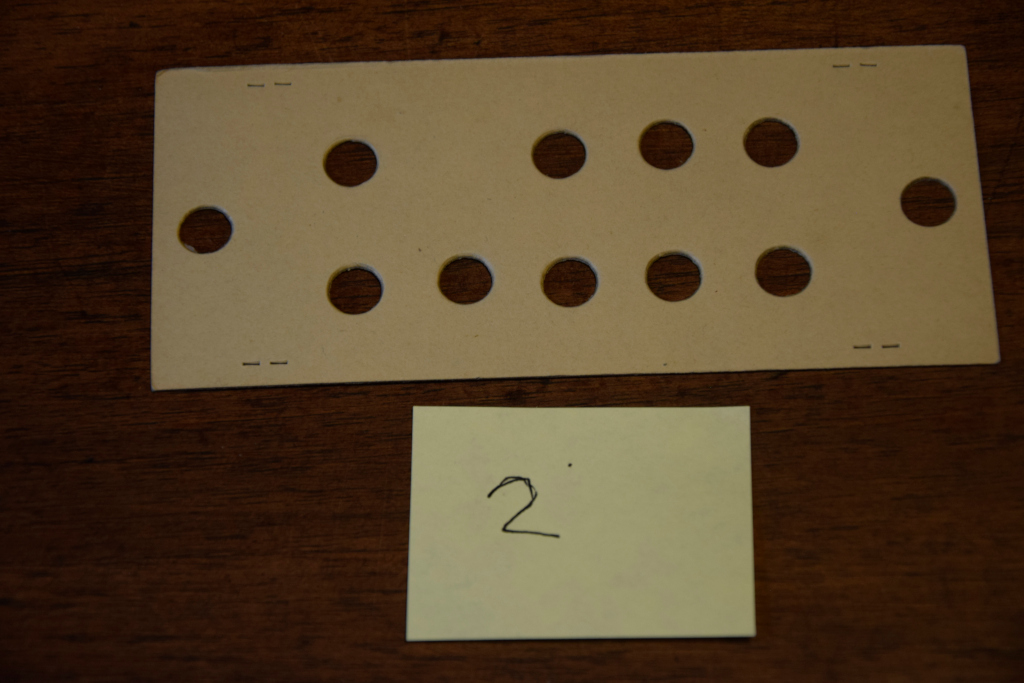} & \includegraphics[width=0.3\linewidth]{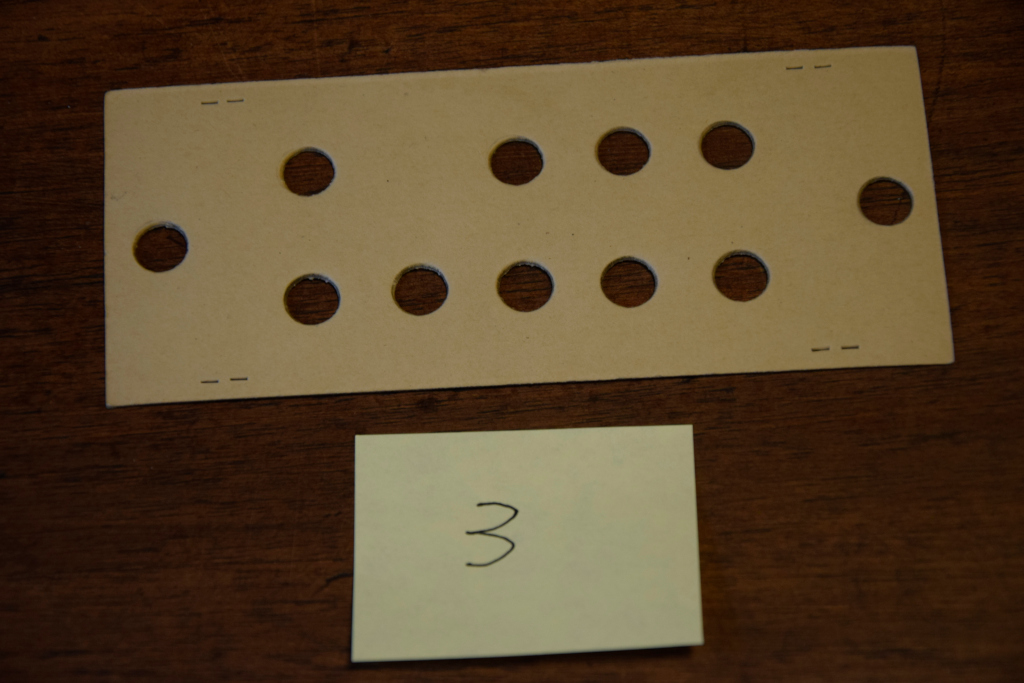} \\
  \includegraphics[width=0.3\linewidth]{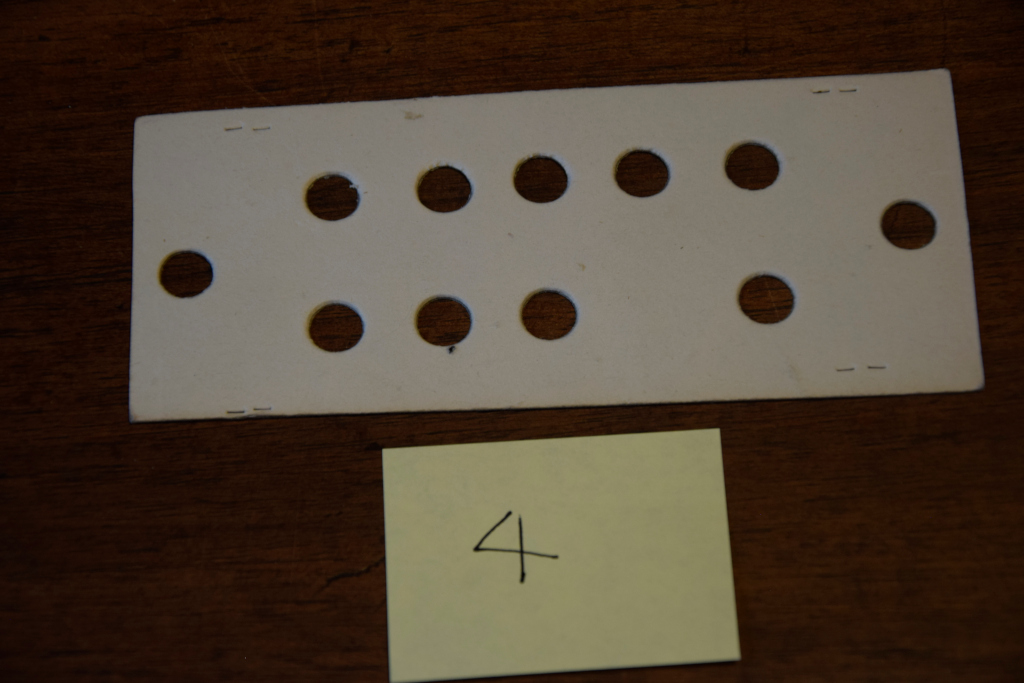} & \includegraphics[width=0.3\linewidth]{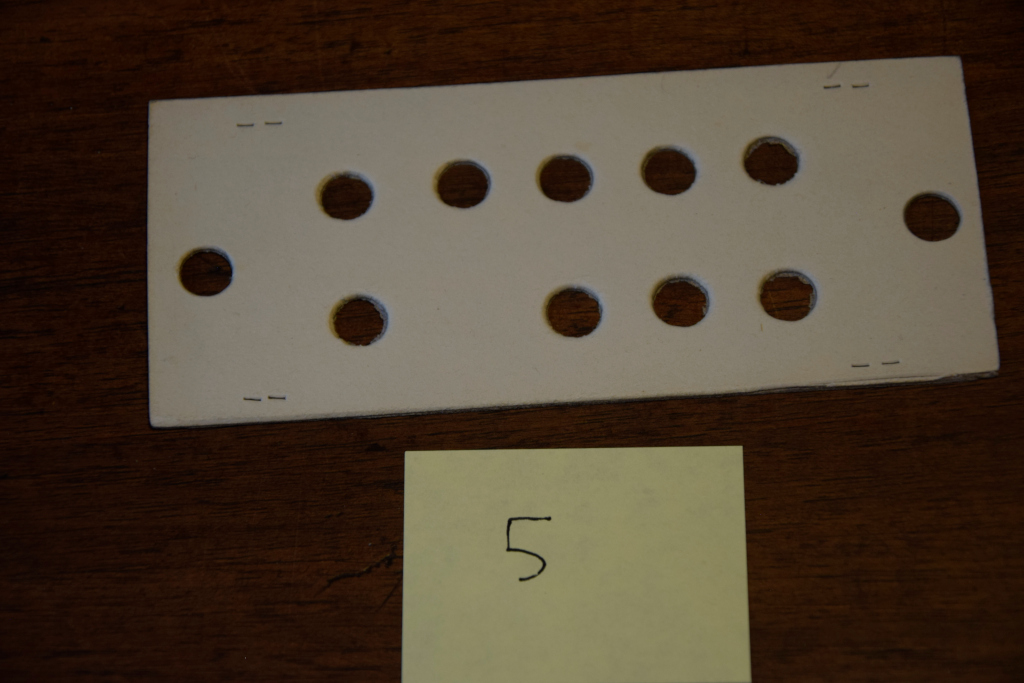} & \includegraphics[width=0.3\linewidth]{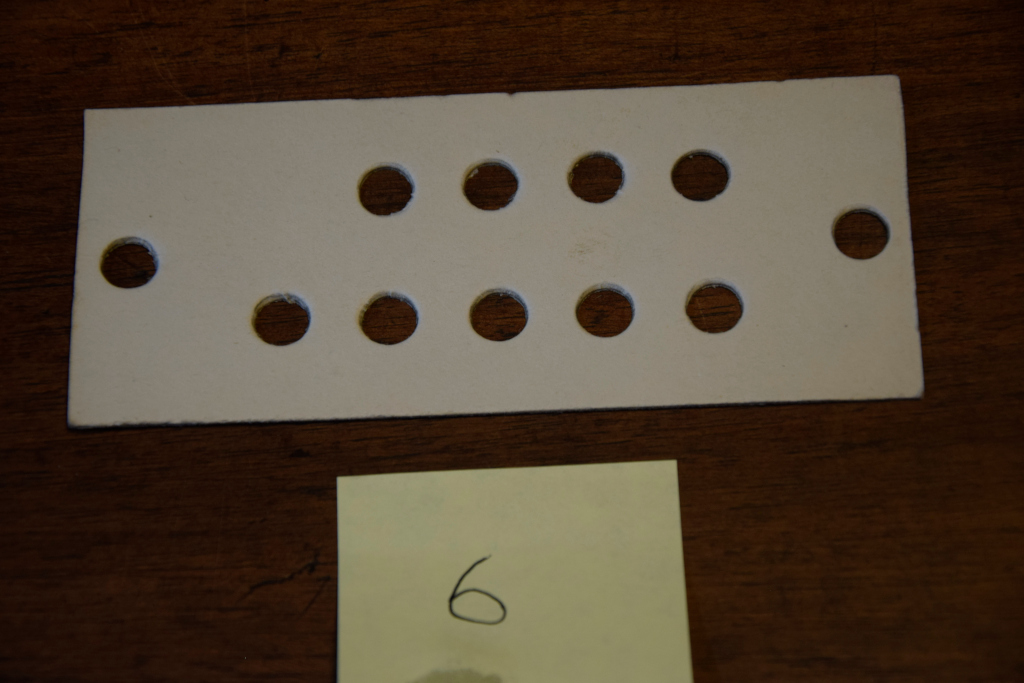} \\
  \includegraphics[width=0.3\linewidth]{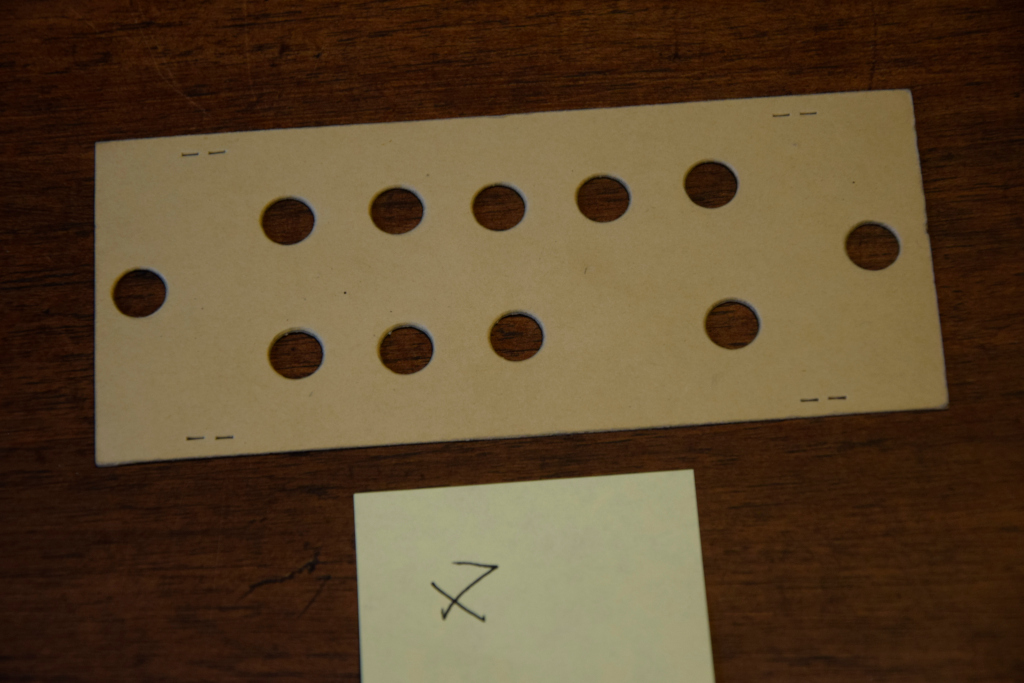} & \includegraphics[width=0.3\linewidth]{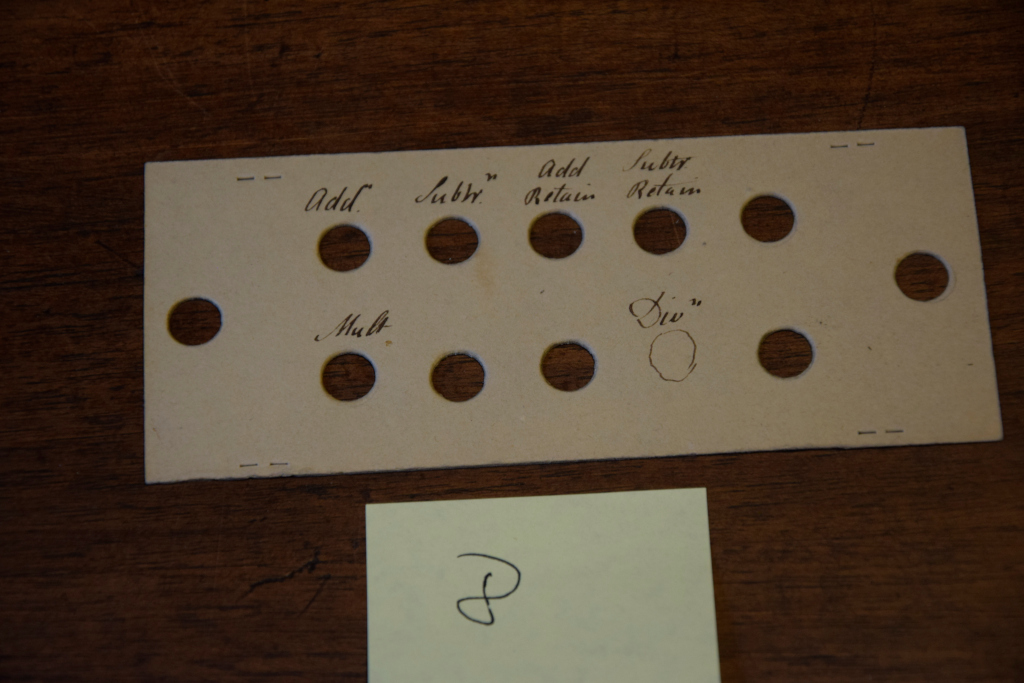} & \includegraphics[width=0.3\linewidth]{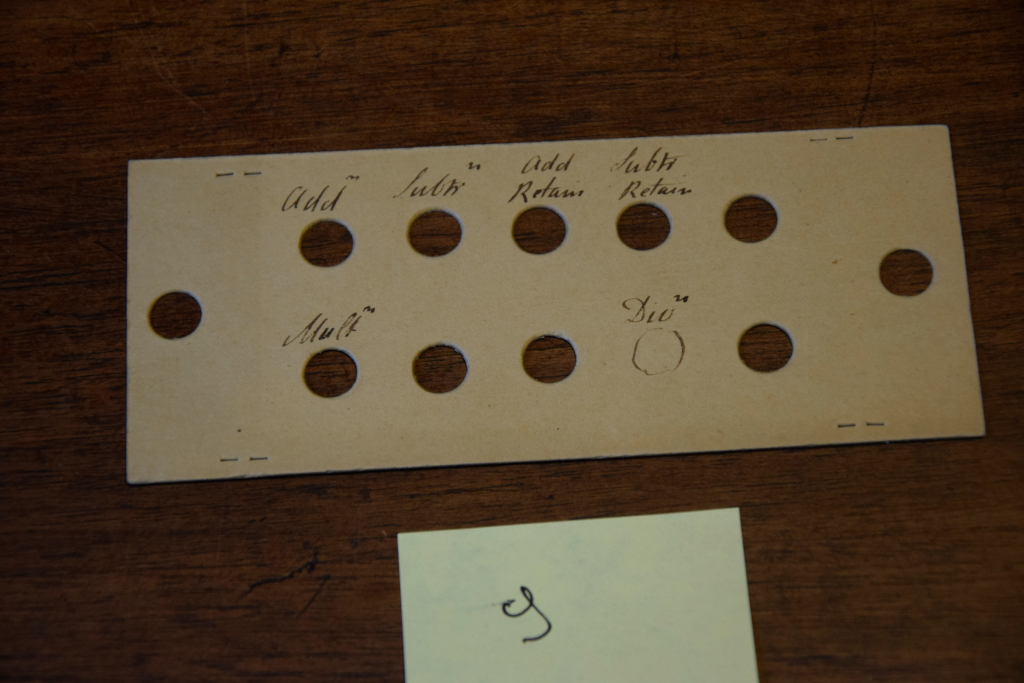} \\
  \includegraphics[width=0.3\linewidth]{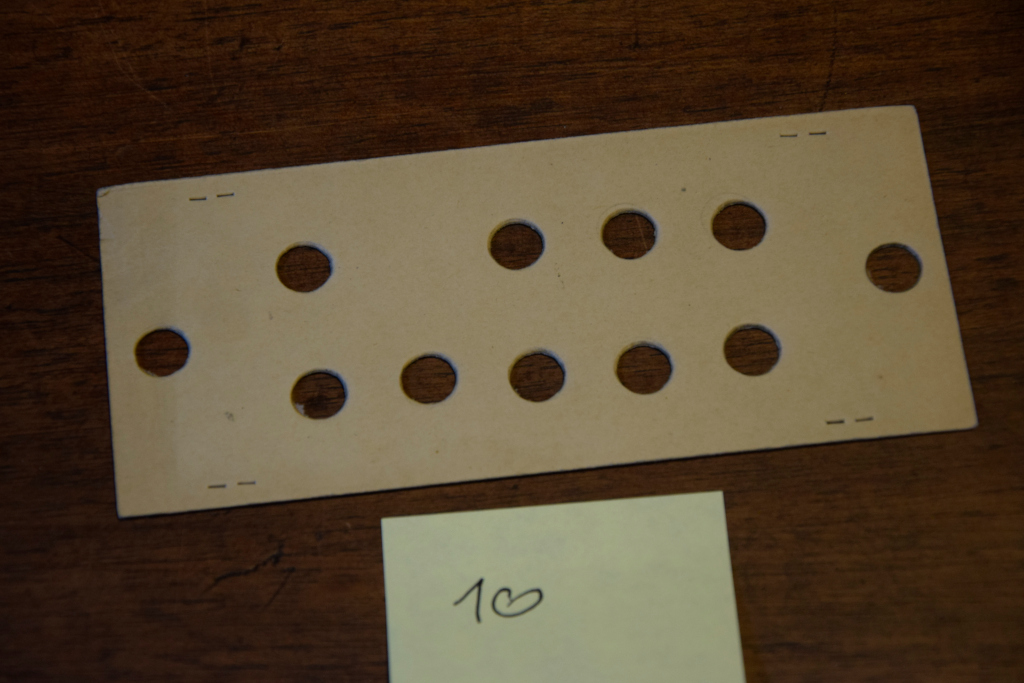} & \includegraphics[width=0.3\linewidth]{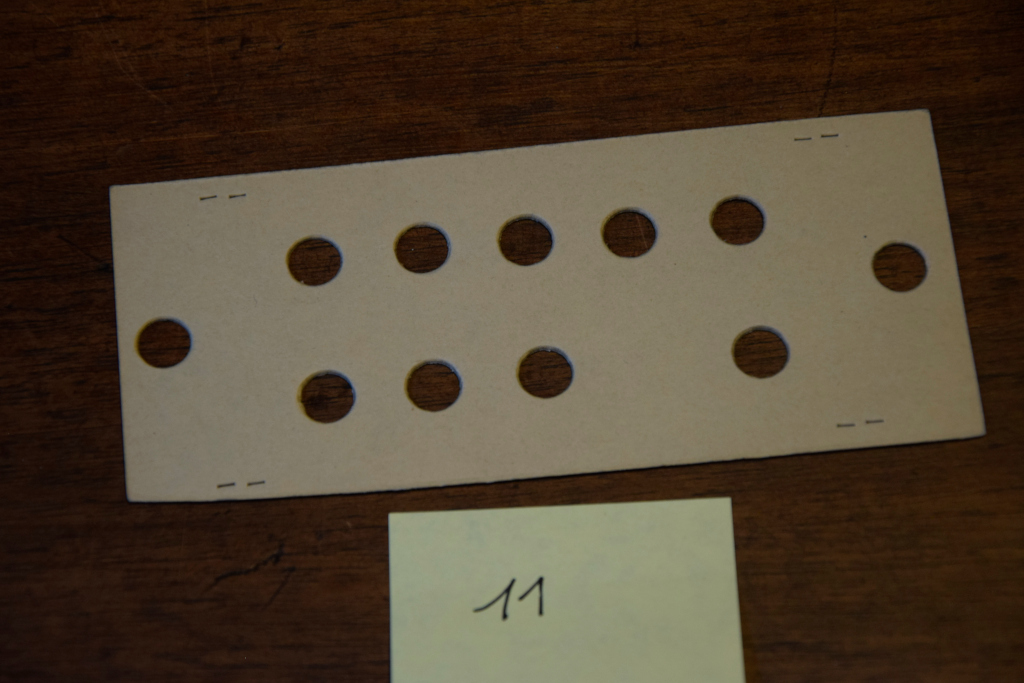} & \includegraphics[width=0.3\linewidth]{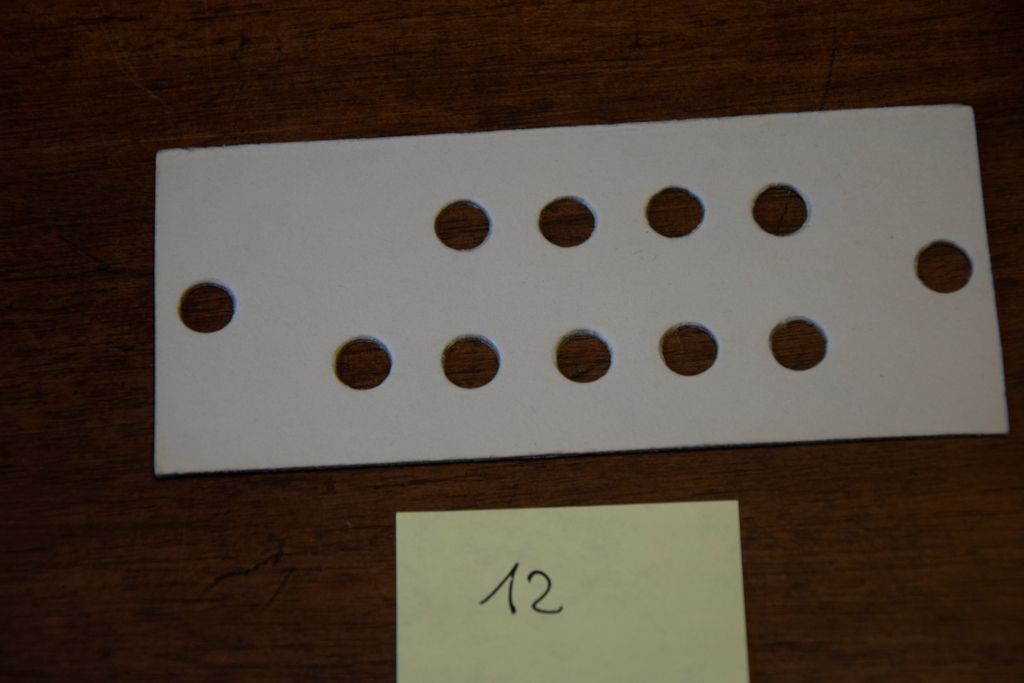} \\
\end{tabular}

\caption{The cards from 1 to 12.}

\label{fig:1}

\end{figure}

\begin{figure}[H]

\centering


\setlength{\tabcolsep}{4pt}    

\renewcommand{\arraystretch}{1.0}  

\begin{tabular}{ccc} 
\includegraphics[width=0.3\linewidth]{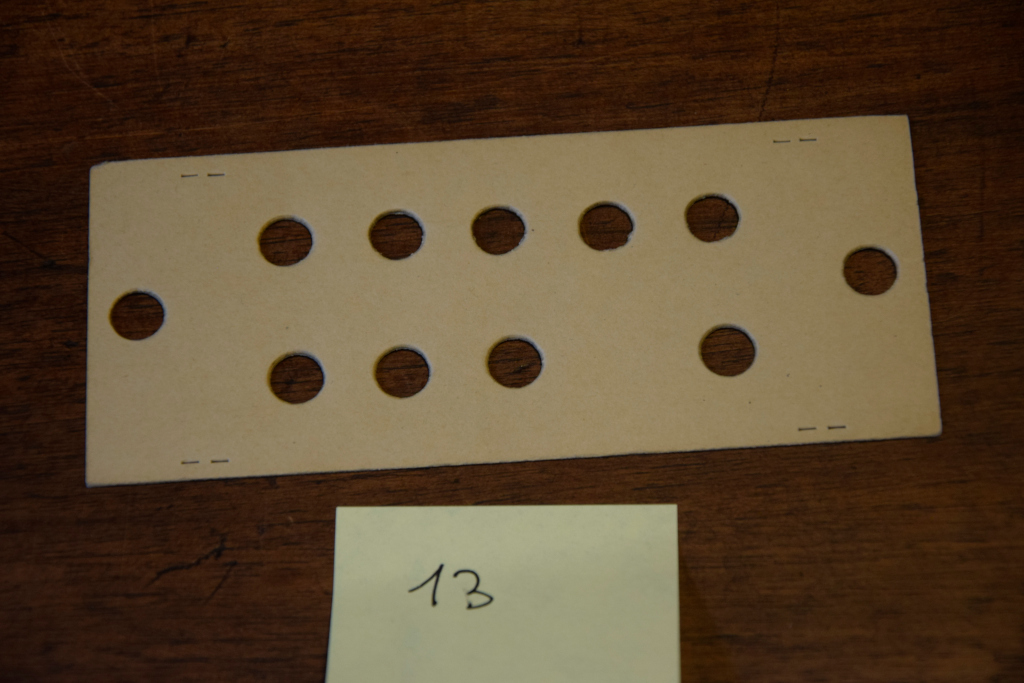} & \includegraphics[width=0.3\linewidth]{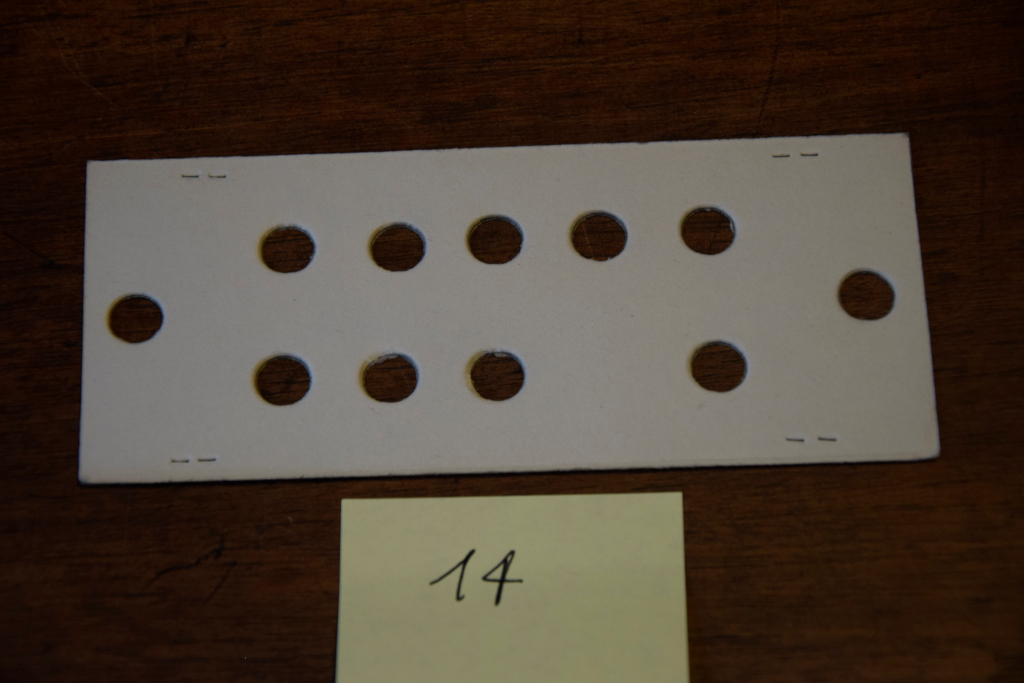} & \includegraphics[width=0.3\linewidth]{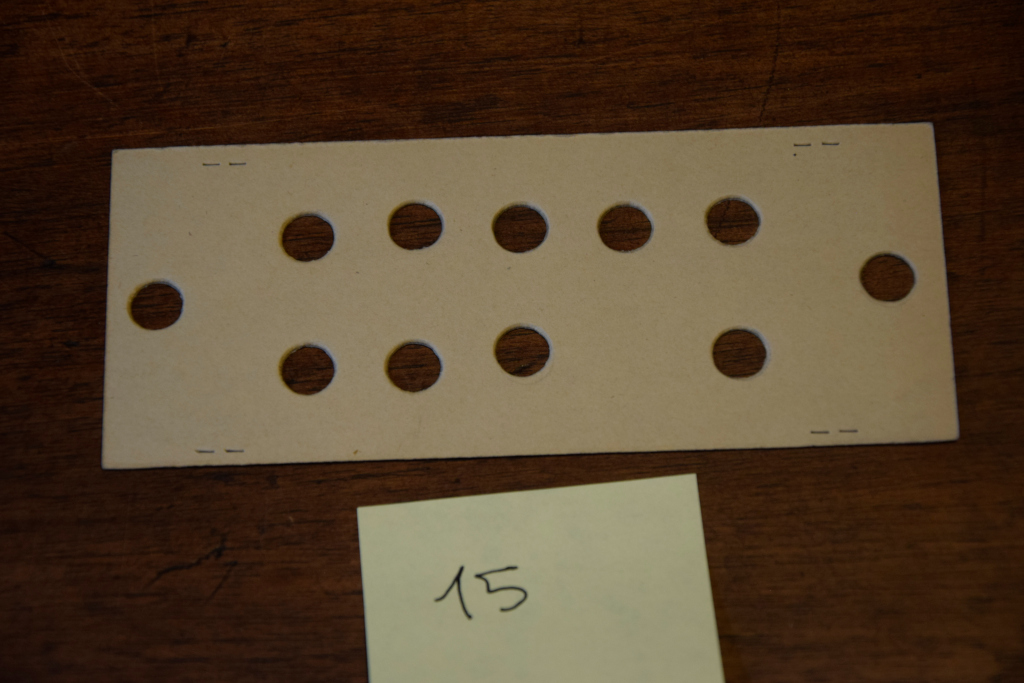} \\
  \includegraphics[width=0.3\linewidth]{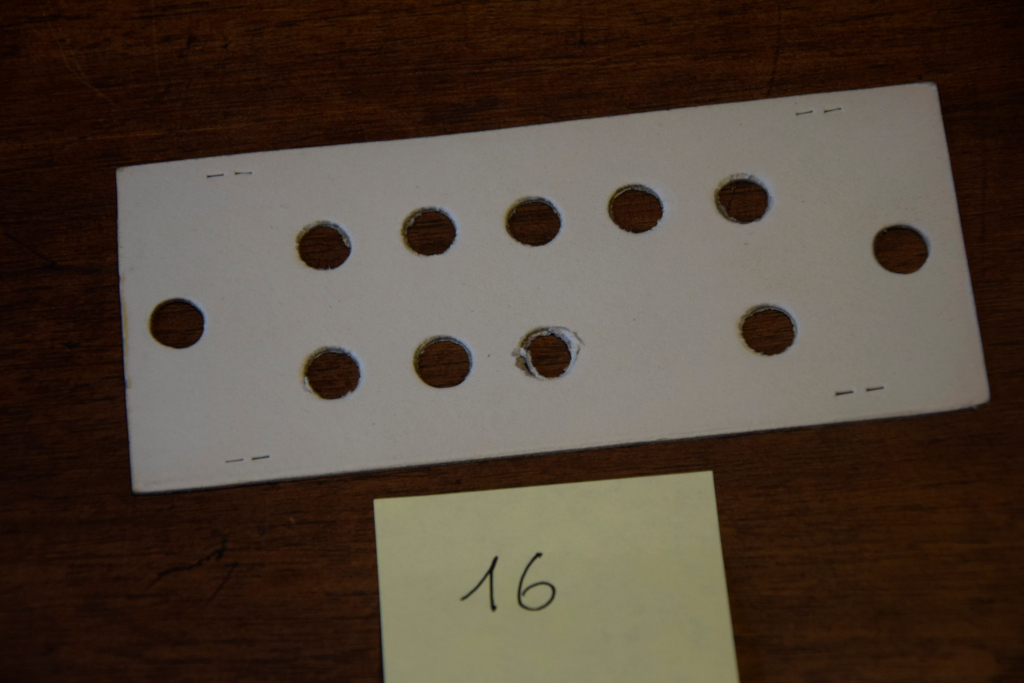} & \includegraphics[width=0.3\linewidth]{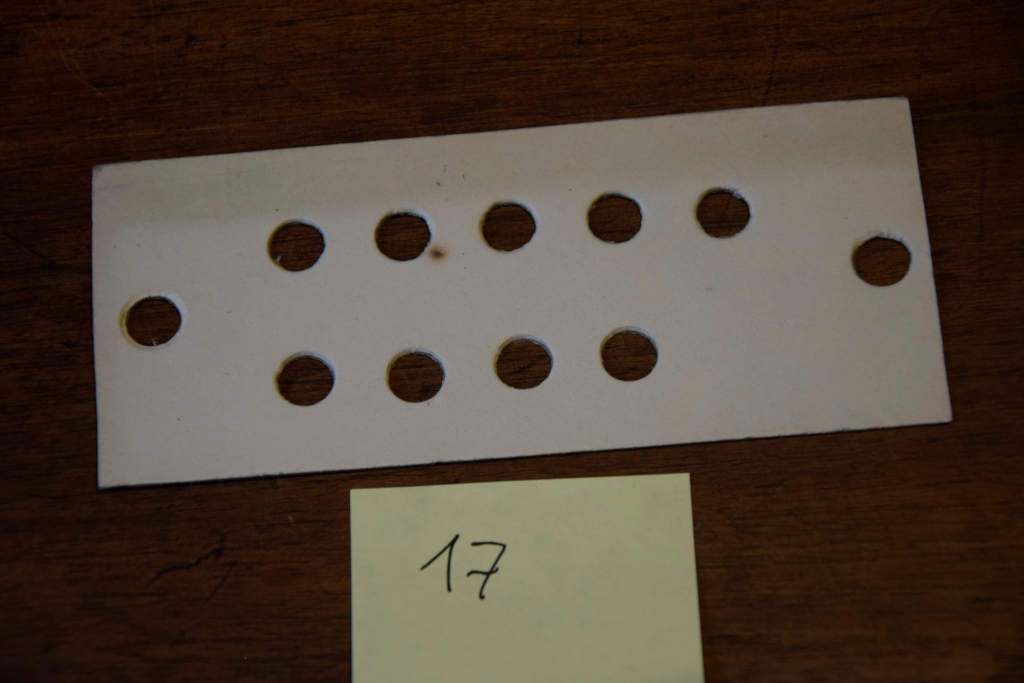} & \includegraphics[width=0.3\linewidth]{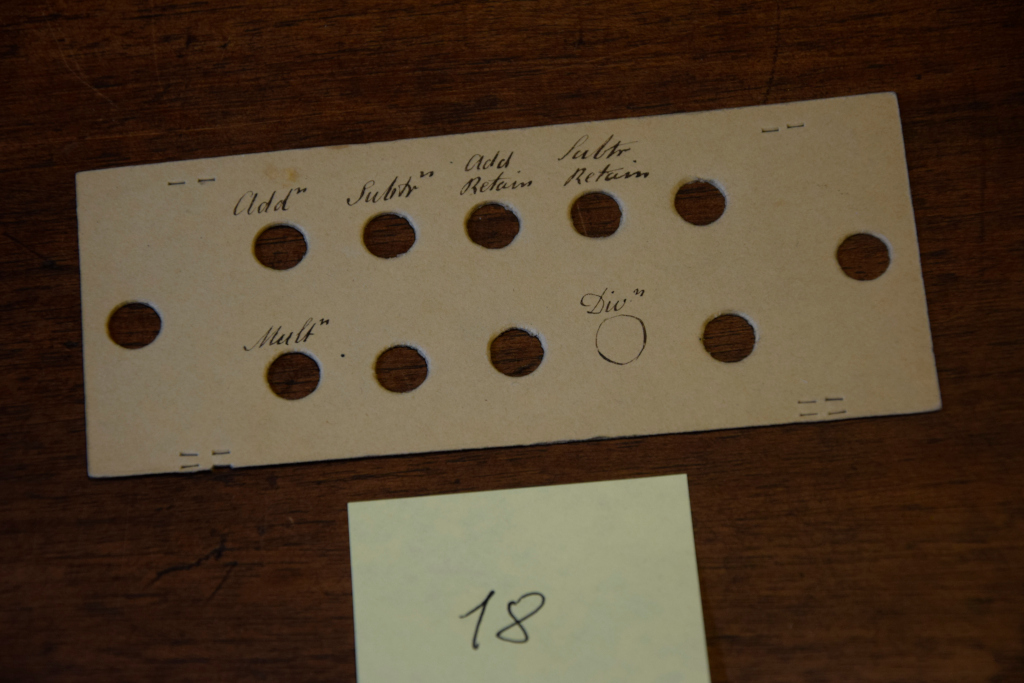} \\
  \includegraphics[width=0.3\linewidth]{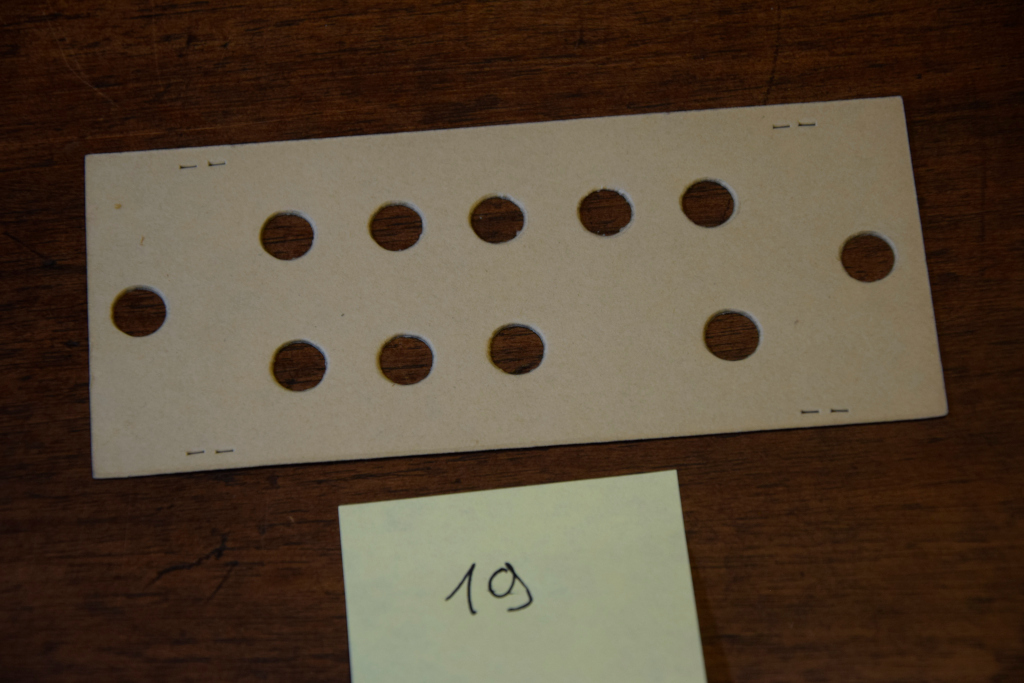} & \includegraphics[width=0.3\linewidth]{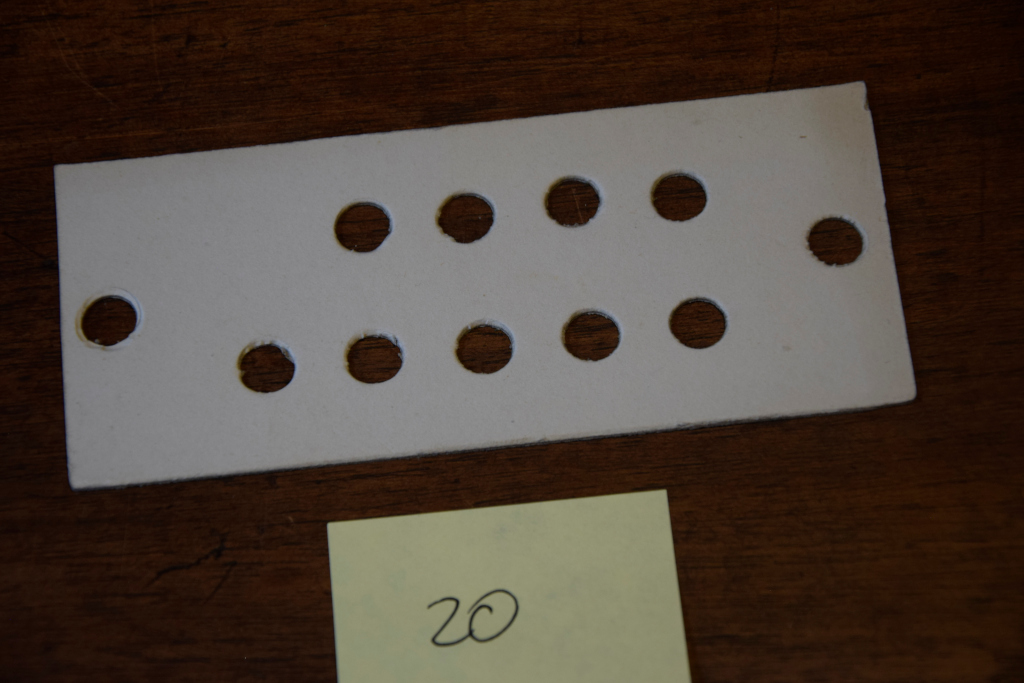} & \includegraphics[width=0.3\linewidth]{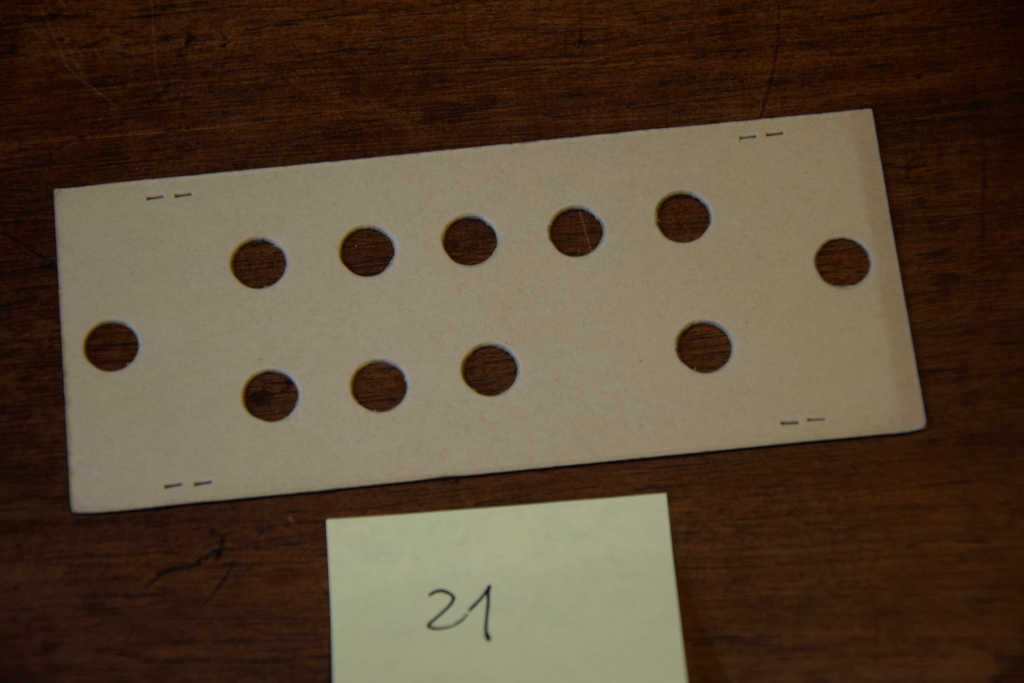} \\
  \includegraphics[width=0.3\linewidth]{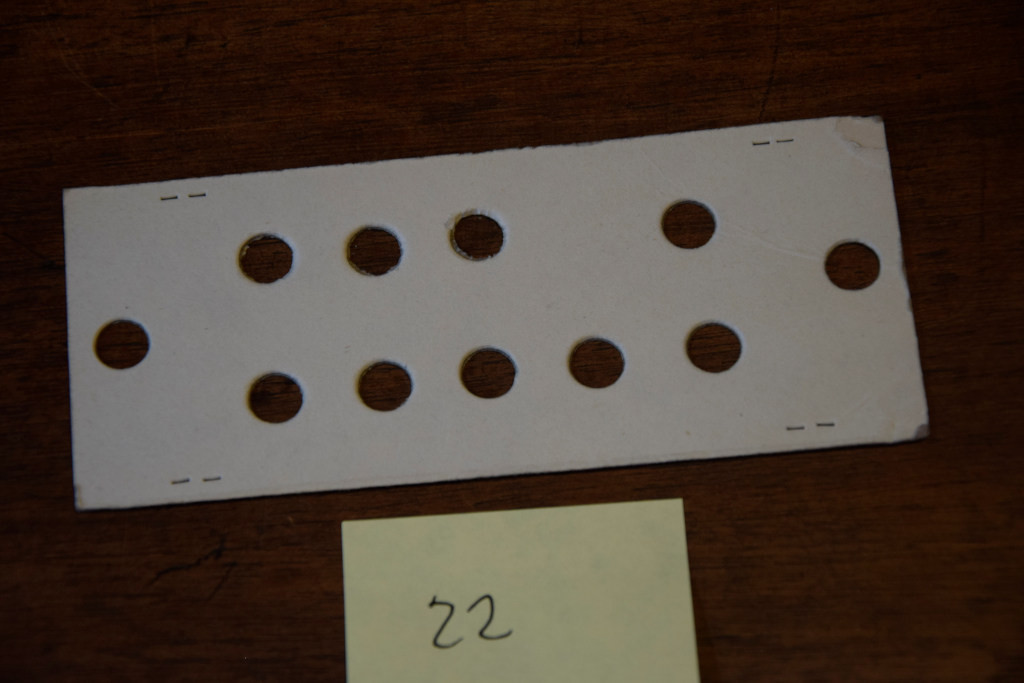} & \includegraphics[width=0.3\linewidth]{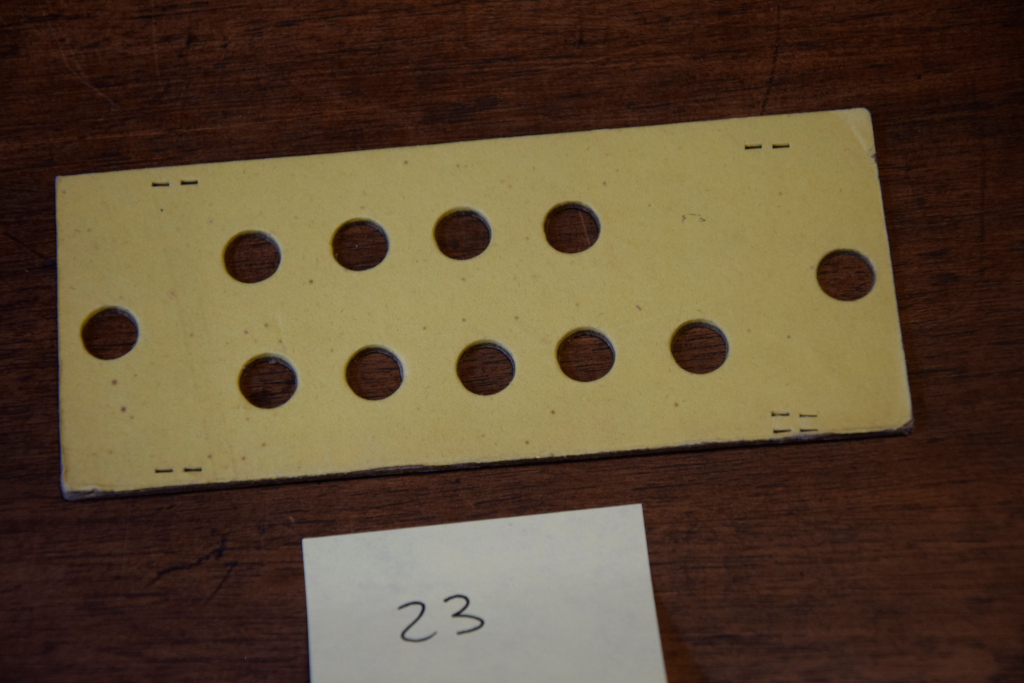} & \includegraphics[width=0.3\linewidth]{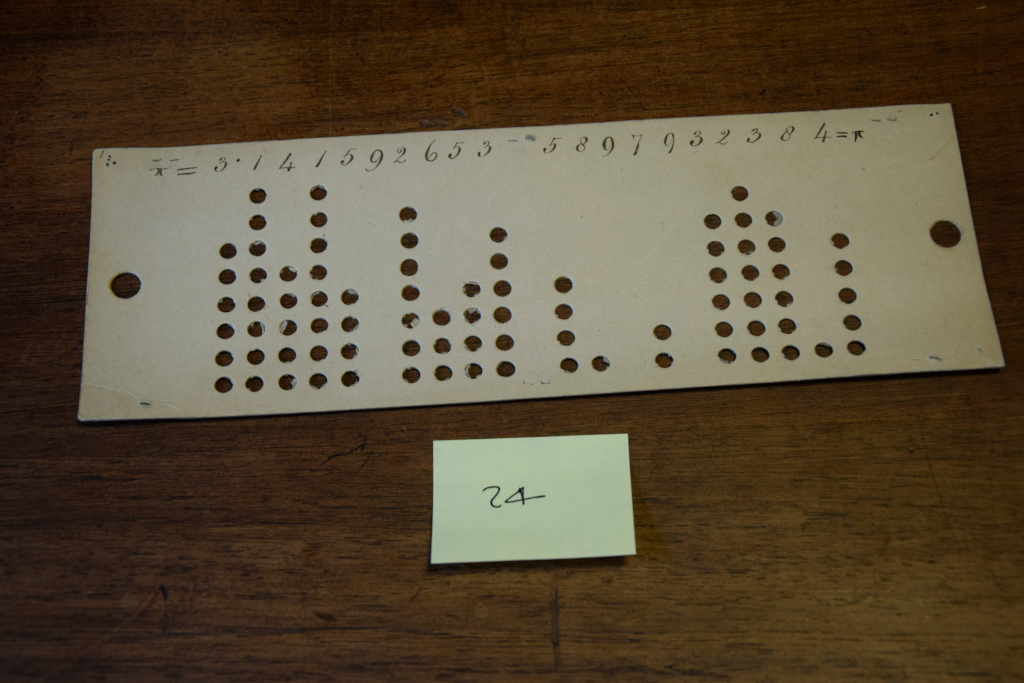} \\
  \includegraphics[width=0.3\linewidth]{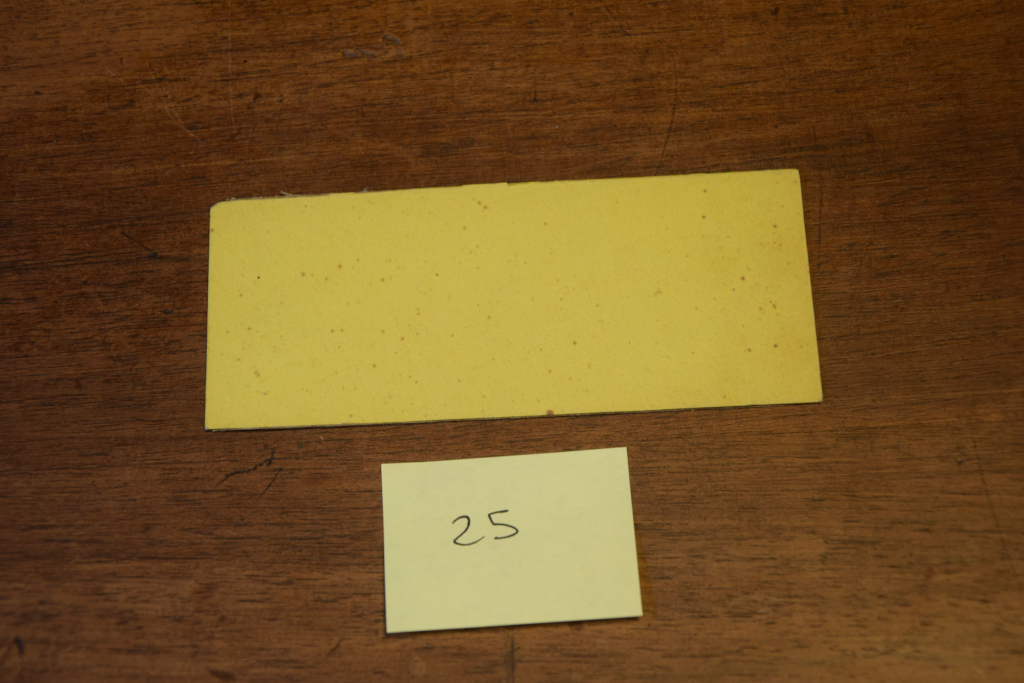} & \includegraphics[width=0.3\linewidth]{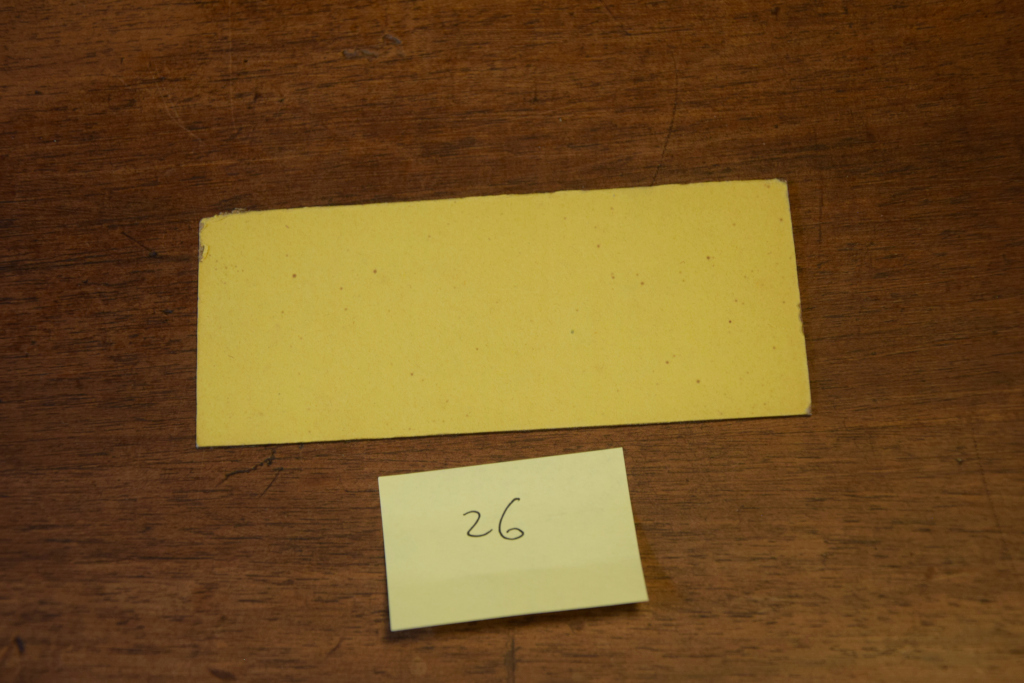}
\end{tabular}

\caption{The remaining cards, from 13 to 26.}

\label{fig:2}

\end{figure}

\begin{figure}[H]

\centering


\setlength{\tabcolsep}{4pt}    

\renewcommand{\arraystretch}{1.0}  

\includegraphics[width=0.5\linewidth]{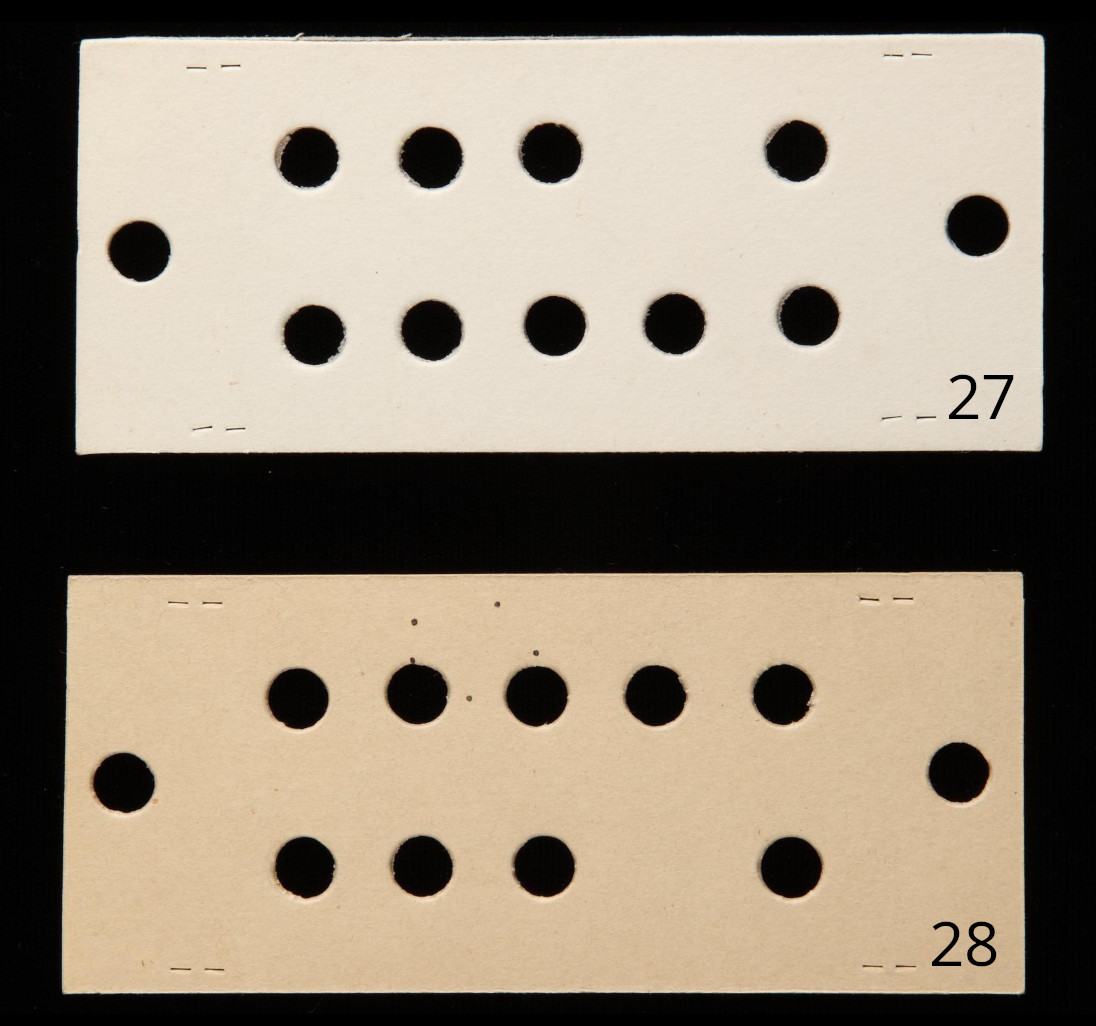}

\caption{The cards 27 and 28 donated to the Smithsonian Institution.}

\label{fig:3}

\end{figure}

With the authorization of the Accademia delle Scienze di Torino, we photographed the 26 cards held there (Figures \ref{fig:1} and \ref{fig:2}). The two Smithsonian cards are reproduced in Figure \ref{fig:3}. Our analysis uses the reported perforation patterns, visible annotations and physical orientation of the artifacts. The numbers 1--28 are identifiers used in this study. No contemporaneous evidence establishing that these identifiers reproduce Babbage's original execution sequence is presented here. Consequently, ascending card-number order is considered separately as a hypothetical ordering rather than treated as historical fact. Sterling's account also describes an apparently unordered collection when examined in 2017 \cite{sterling2017}.

Cards 1--23 and 27--28 are classified as candidate operation cards; card 24 is a number card bearing the constant $\pi$. Cards 25 and 26 are blank. They could have served as separators or samples, but no surviving instruction establishes their function. The following analysis therefore considers 25 candidate operation cards and does not assign control-flow semantics to the blank cards.

\subsection{The operation cards}

\begin{figure}[H]

\centering

\includegraphics[width=0.7\linewidth]{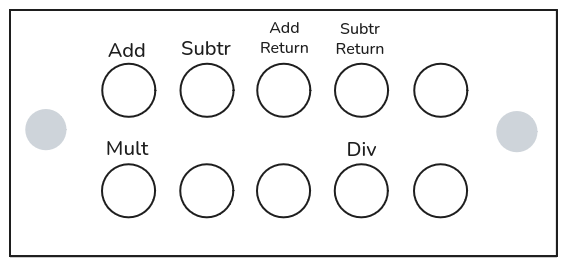} \\

\caption{Reconstructed layout of the operation card; the operation labels are the proposed decoding used in this study.}

\label{fig:4}

\end{figure}

An operation card was intended to configure the mill for an arithmetic operation. The Turin cards exhibit a pattern of ten candidate operation positions in two rows of five. We extrapolated the layout shown in Figure \ref{fig:4} from the annotations on cards 8, 9 and 18 and from the geometry of the cards. The proposed layout includes the labels Add, Subtr, Add Return, Subtr Return, Mult and Div. The labels of the remaining positions are not established here. In this interpretation, the absence of a perforation at a designated position selects the operation. Two additional holes, represented in grey in the diagram, appear to serve a mounting or alignment function.

\begin{figure}[H]

\centering

\includegraphics[width=0.8\linewidth]{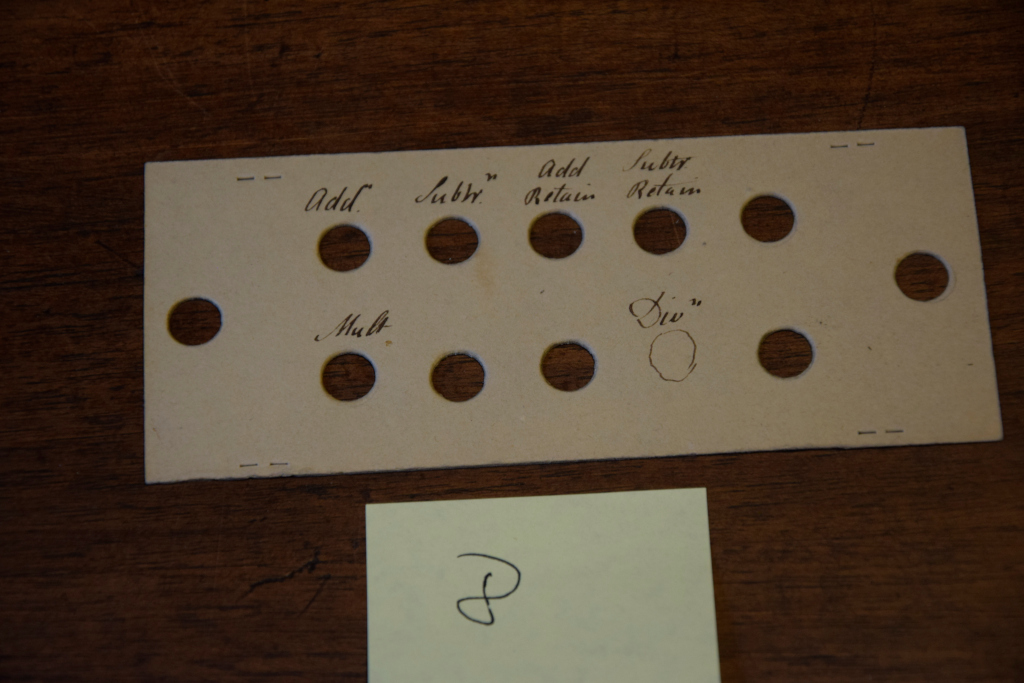} \\

\caption{The \textit{Div} operation of cards 8 (same for card 9 and 18).}

\label{fig:5}

\end{figure}

\begin{figure}[H]

\centering

\includegraphics[width=0.7\linewidth]{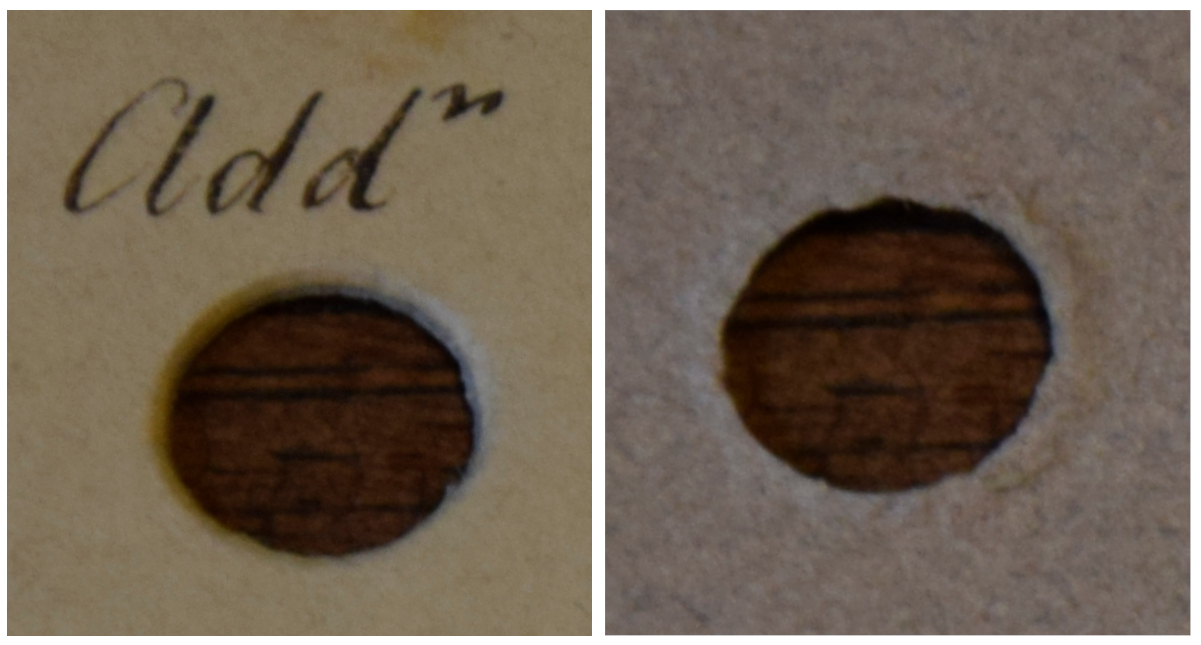} \\

\caption{A detail of card 18. Front is on the left, back is on the right where we can see the raised rim.}

\label{fig:card_sides}

\end{figure}

Cards 8, 9 and 18 bear an annotation identifying division (Figure \ref{fig:5}). These provide direct evidence for that operation and the corresponding orientation. The assignments of the other operations are interpretations of the proposed layout, not independent handwritten confirmations of every operation. We distinguished the front from the back by observing the slight raised rim caused by displaced cardboard fibres during perforation (Figure \ref{fig:card_sides}). This establishes a physical orientation criterion but does not by itself resolve the meaning of each operation position.

Table \ref{tab:operations} reports the resulting assignments, retaining the three unresolved cards without a proposed physical decoding. More detailed photographic evidence and a comparison with dated operation-card drawings will be needed to confirm the unannotated assignments. In particular, no explanation of the unresolved patterns of cards 1, 17 and 23 is assumed.

\begin{table}[htbp]
\centering
\caption{Proposed decoding of the candidate operation cards. The identifiers do not establish original sequence.}
\label{tab:operations}
\begin{tabular}{rl@{\qquad}rl}
\toprule
Card & Operation & Card & Operation \\
\midrule
1 & Unknown & 14 & Div \\
2 & Subtr & 15 & Div \\
3 & Subtr & 16 & Div \\
4 & Subtr & 17 & Unknown \\
5 & Div & 18 & Div (annotated) \\
6 & Add & 19 & Div \\
7 & Div & 20 & Add \\
8 & Div (annotated) & 21 & Div \\
9 & Div (annotated) & 22 & Subtr Return \\
10 & Subtr & 23 & Unknown \\
11 & Div & 27 & Subtr Return \\
12 & Add & 28 & Div \\
13 & Div & & \\
\bottomrule
\end{tabular}
\end{table}

Of the 25 candidate operation cards, 22 have a proposed arithmetic identification: 13 Div, four Subtr, three Add and two Subtr Return. Three remain unidentified. No card has been positively identified as Mult or Add Return. Div accounts for $13/25=52\%$ of the candidate operation cards, or $13/22\simeq59.1\%$ of those with proposed assignments.

The Return labels merit particular caution. Menabrea and Lovelace describe arrangements for restoring operands to the store when they are needed again \cite{MenabreaLovelace1843Sketch}; this does not establish the precise function of the Return position on the Turin cards. It might refer to a particular transfer, restoration, or another mechanical state. In the numerical reconstructions below, Subtr Return is treated conditionally as an arithmetic subtraction with an unspecified additional mechanical effect. The presence of these cards is not in itself evidence of a test, branch or repeated cycle.

\subsection{The number card}

\begin{figure}[H]

\centering

\includegraphics[width=0.9\linewidth]{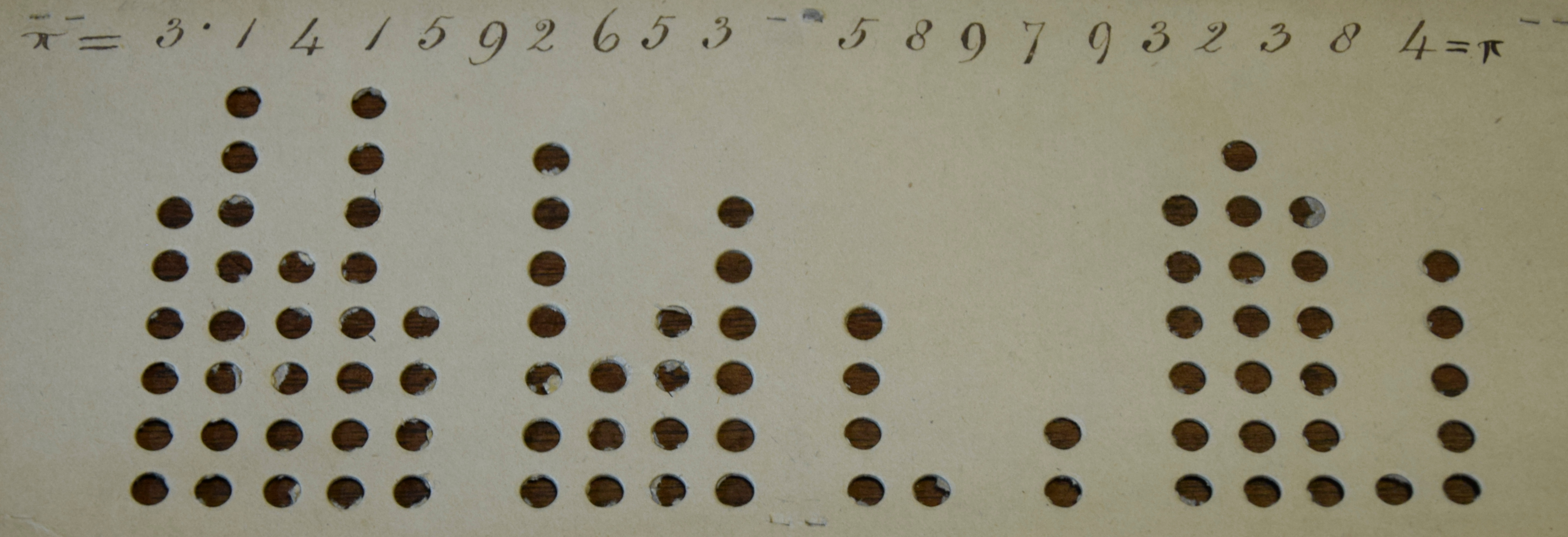} \\

\caption{A detail of card 24 with $\pi$ constant.}

\label{fig:pi_greco}

\end{figure}

Card 24 bears the numerical value
\begin{equation}
 P=3.1415926535897932384,
 \label{eq:reference}
\end{equation}
which is $\pi$ truncated to 19 decimal places (20 significant digits). Figure \ref{fig:pi_greco} reproduces a detail of this card. The interpretation of the digits is consistent with the identification reported by Sterling \cite{sterling2017}.

In our proposed reading, each digit is represented by a vertical column with eight possible perforations. A fully perforated column represents 1 and a column without perforations represents 9. If $n$ denotes the number of unperforated positions, the digit is $n+1$; for example, the first column has two unperforated positions and represents 3. This yields the observed digits 1--9, but not zero. No zero occurs in the displayed 20-digit truncation of $\pi$. The decimal scaling in our calculations follows the identification of the numeral as $\pi$; no independent machine-readable decimal-point encoding is established here.

\begin{figure}[H]

\centering

\includegraphics[width=0.7\linewidth]{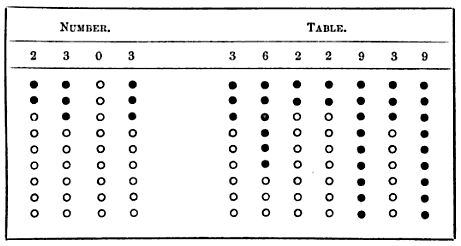} \\

\caption{A number/table card illustrated by Babbage in his 1864 account.}

\label{fig:babbage_card}

\end{figure}

Babbage's 1864 account illustrates a number/table card with nine possible hole positions in each vertical digit column and a representation of zero (Figure \ref{fig:babbage_card}, \cite{Babbage1864}). The difference may reflect a simplified demonstration card, a design variant or an incomplete interpretation of the Turin encoding. The later illustration should not be assumed to reproduce the exact mechanism envisaged in 1840.

\section{Historical context for computational reconstruction}

Giovanni Antonio Amedeo Plana (1781--1864), Royal Astronomer in Turin, had published his extensive \emph{Th\'eorie du Mouvement de la Lune} in 1832 \cite{Plana1832}. Mathematical astronomy required the evaluation of series and recurrent calculations, making it a plausible application of Babbage's proposed machine. The documented connection with Plana, however, is general evidence of a scientific context, not proof that the cards encode a particular trigonometric calculation.

The strongest documentary connection to the surviving number card is found in Menabrea's 1842 memoir \cite{Menabrea1842} and its English translation of 1843 \cite{MenabreaLovelace1843Sketch}. Menabrea considers the product now associated with Wallis,
\begin{equation}
 \pi=2\prod_{k=1}^{\infty}\frac{(2k)^2}{(2k-1)(2k+1)}.
 \label{eq:wallis}
\end{equation}
He uses this example to explain why an infinite calculation cannot be completed by the engine, but why a dedicated number card could directly supply $\pi$ when that constant is required. The memoir then introduces number cards as a means of providing recurring numerical constants. This is direct evidence of the concept of a $\pi$ number card in the contemporary description of the AE, but it does not explicitly identify the surviving Turin artifact, specify its associated operation cards, or describe the proposed Gregory--Leibniz error calculation.

Babbage's later account also describes verifying the index of a numerical table card by subtraction before using its contents \cite{Babbage1864}. This provides historical evidence for arithmetic checks in the design, although the 1864 example concerns a table index, not the numerical accuracy of an approximation to $\pi$. It cannot establish the purpose of the two Subtr Return cards.

The manuscripts in BAB/L provide further context. Table \ref{tab:babbage_programs} summarizes the catalogue descriptions; these are not claimed to be a complete inventory of all Babbage's programs or a step-by-step examination of all archival sheets. In particular, series BAB/F contains additional early traces, and BAB/L/027 is a list of variables rather than a complete program \cite{SMG_BABL}. The existence of recurrent series and astronomical calculations in the archive supports the historical plausibility of numerical series evaluation; the catalogue descriptions alone do not identify the Turin computation.

\begin{table}[htbp]

\centering

\small

\caption{Summary of the BAB/L catalogue descriptions of mathematical notations (1836--15 August 1840).}

\label{tab:babbage_programs}

\begin{tabularx}{\textwidth}{lX}
\toprule
\textbf{Archive reference} & \textbf{Mathematical program or calculation} \\
\midrule
BAB/L/001 & Solution of two simultaneous equations \\
BAB/L/002 & Polynomial division by a linear factor \\
BAB/L/003 & Polynomial division by a quadratic factor \\
BAB/L/004 & Solution of linear equations \\
BAB/L/005 & Reduction of a system of three equations to two \\
BAB/L/006 & Alternative reduction of three simultaneous equations \\
BAB/L/007 & Reduction of a system of four equations to three \\
BAB/L/008 & Tabulation of a second-degree polynomial by finite differences \\
BAB/L/009 & Tabulation of a third-degree polynomial by finite differences \\
BAB/L/010 & Tabulation of a fourth-degree polynomial by finite differences \\
BAB/L/011 & Computation of series using recurrence relations \\
BAB/L/012 & Recurrence relations involving quadratic functions \\
BAB/L/013 & Multiplication of two polynomials \\
BAB/L/014 & Multiplication of two cosine series \\
BAB/L/015 & Calculation of an unknown from three simultaneous equations \\
BAB/L/016 & Elimination of variables in systems of three and five equations \\
BAB/L/017 & Astronomical calculation of the elliptic radius vector \\
BAB/L/018 & Alternative calculation of the elliptic radius vector \\
BAB/L/019 & Elimination of a variable from four equations \\
BAB/L/020 & Solution of a system of three equations \\
BAB/L/021 & Reduction of four equations \\
BAB/L/022 & Reduction of three equations \\
BAB/L/023 & Multiplication formula \\
BAB/L/024 & Recurrence relations involving linear and quadratic functions \\
BAB/L/025 & Algebraic calculation \\
BAB/L/026 & Numerical evaluation of a formula \\
BAB/L/027 & Table of variables, signs and coefficients \\
\bottomrule
\end{tabularx}

\end{table}

\section{Computational reconstruction}
\label{sec:reconstruction}

\subsection{Method and assumptions}

We use abductive reasoning \cite{Dellsén_2024} to compare historically plausible computations against the observed artifacts. The objective is to test compatibility and identify discriminating evidence, not to infer a unique program from operation frequencies. We distinguish (i) compatibility with the proposed arithmetic inventory, (ii) compatibility with ascending research identifiers, (iii) availability of the mathematical method before September 1840, and (iv) direct documentary support for the association with the cards. An algorithm can satisfy the first two criteria without having been used by Babbage.

The AE's operation cards specify arithmetic states of the mill; variable cards supply operands and direct results to store columns. Menabrea explicitly illustrates how an operation card could be retained for several consecutive operations \cite{MenabreaLovelace1843Sketch}. Hence the number of physical operation cards need not equal the number of executed arithmetic operations. For the reconstructions in this section we deliberately test a restricted, straight-line model in which each included physical card accounts for one arithmetic step, with no reuse, branching or looping. This is a testable modelling choice, not a reconstruction of the mechanical card readers.

No variable cards or additional number cards are identified in the surviving collection. The traces accordingly specify all assumed initial data, operand and destination columns, and intermediate results. Values can be retained or restored as described in Menabrea's account; our traces use separate destination columns and assume all operands remain available. They do not reconstruct the individual supplying, receiving and restoring variable cards, decimal gearing, or the mechanical semantics of Return. Input values other than $P$ are hypothetical, and may have been entered by hand, supplied by missing cards or calculated by an additional procedure. These alternatives are not established by the artifacts.

For the full-inventory reconstructions, we test the same tentative arithmetic assignments: card 1 is subtraction, cards 17 and 23 are addition, and cards 22 and 27 are subtraction with the Return qualification. This gives 13 divisions, five additions and seven subtractions. The three unknown cards could instead have different functions; the numerical assignment is not evidence that their perforations have been decoded. We also test a simpler Wallis variant under the same tentative assignments, allowing unused cards.

Appendix \ref{app:traces} contains complete hypothetical arithmetic traces in the style of the operation, variable and result columns of Menabrea's and Babbage's notations. Each row specifies one candidate card, the mill operation, two store operands, the receiving column and its value. The arithmetic was evaluated using exact rational numbers with $P$ as in Eq.~\eqref{eq:reference}, then rounded for display. This is an abstract arithmetic simulation, not an assertion of the AE's historical fixed-point precision or a mechanical simulation. Results reported as discrepancies use the card value, rather than a modern value of $\pi$.

\subsection{H1: Direct Gregory--Leibniz implementation}

The Gregory--Leibniz expansion
\begin{equation}
 \frac{\pi}{4}=\arctan(1)=\sum_{k=0}^{\infty}\frac{(-1)^k}{2k+1}
 \label{eq:gregory}
\end{equation}
provides a particularly simple illustration of a circular function through a series \cite{Grzesik2024}. Consider the partial sum of twelve terms,
\begin{equation}
 S_{12} = 1 - \frac{1}{3} + \frac{1}{5} - \frac{1}{7} + \frac{1}{9} - \frac{1}{11} + \frac{1}{13} - \frac{1}{15} + \frac{1}{17} - \frac{1}{19} + \frac{1}{21} - \frac{1}{23},\qquad
 E_1=\frac{P}{4}-S_{12}.
\end{equation}
With unity, the odd denominators 1 through 23, and 4 available in the store, the twelve reciprocals require twelve divisions, and their accumulation requires five additions and six subtractions. Dividing $P$ by 4 and subtracting the partial sum uses one further division and one subtraction. Thus the arithmetic inventory is 13 divisions, five additions and seven subtractions.

This implementation explicitly evaluates $1/1$ rather than simply using the stored unity. It is an optional uniformity convention, not a documented historical practice in this program. Omitting that operation would yield 24 arithmetic steps. The complete hypothetical trace is in Table \ref{tab:traceH1}. It gives
\begin{align}
 S_{12}&=0.76460069148183295444\ldots,\\
 E_1&=0.02079747191561535516\ldots .
\end{align}
The modern explanatory conversion $4S_{12}\simeq3.05840276592733181776$ has a relative error of approximately $2.65\%$ with respect to $P$. The multiplication by 4 is not executed by the proposed deck. This slow convergence makes the example more plausible as an illustration of series accumulation or approximation discrepancy than as a practical method for astronomical tables.

H1 fits the aggregate counts but requires a hypothetical rearrangement. In ascending identifier order, three identified subtractions (cards 2--4) precede the first identified division (card 5); with the adopted assignment of the unknown cards, card 1 is also subtraction. These cannot be the first reciprocal-accumulation operations of the direct trace. The recorded order is therefore not compatible with this particular implementation unless other preliminary operations or already computed terms are introduced.

\subsection{H2: Split arctangent implementation}

A historically available alternative follows from the addition law of the tangent,
\begin{equation}
 \frac{\pi}{4}=\arctan\left(\frac12\right)+\arctan\left(\frac13\right),
 \label{eq:splitidentity}
\end{equation}
where both angles are positive and their sum is in the first quadrant. Euler used this identity in a work written in 1779 and published in 1798 \cite{Euler1798E705}. Euler's publication establishes that the identity predates the Turin visit; the particular six-term truncations and card mapping below are modern hypotheses, not a transcription of Euler's algorithm or Babbage's manuscripts.

Using the ordinary alternating arctangent series, we define
\begin{equation}
 T_{12}=\sum_{k=0}^{5}\frac{(-1)^k}{(2k+1)2^{2k+1}}
       +\sum_{k=0}^{5}\frac{(-1)^k}{(2k+1)3^{2k+1}},\qquad
 E_2=\frac{P}{4}-T_{12}.
 \label{eq:split}
\end{equation}
If the twelve denominators are precomputed and loaded into the store, each six-term expansion requires six divisions, two additions and three subtractions. Adding the two sums, computing $P/4$, and forming the discrepancy gives exactly 13 divisions, five additions and seven subtractions. No multiplication is executed in this trace, but that is because the denominator powers are supplied as data rather than generated by the AE. Table \ref{tab:traceH2} gives the complete arithmetic sequence.

We obtain
\begin{align}
 T_{12}&=0.78539039696939776482\ldots,\\
 E_2&=0.00000776642805054478\ldots .
\end{align}
The corresponding modern conversion $4T_{12}\simeq3.14156158787759105927$ has an absolute discrepancy of approximately $3.11\times10^{-5}$ with respect to $P$, substantially smaller than that of H1. The advantage comes from evaluating convergent series at arguments less than unity. The costs are a more complicated initial dataset and, as in H1, a rearrangement of the recorded card order. Its exact arithmetic inventory demonstrates that the observed operation frequencies do not uniquely identify the Gregory--Leibniz sum.

\subsection{H3: Paired Gregory--Leibniz implementation respecting the recorded order}
\label{sec:ordered}

We next ask whether a series reconstruction can satisfy the stronger constraint of the recorded card-number sequence without assuming any precomputed reciprocal terms. This is a conditional test, because ascending identifiers are not established as the original order. Pairing successive terms of Eq.~\eqref{eq:gregory} gives
\begin{equation}
 S_{12}=\sum_{j=0}^{5}\left(\frac{1}{4j+1}-\frac{1}{4j+3}\right)
       =\sum_{j=0}^{5}\frac{2}{(4j+1)(4j+3)}.
\end{equation}
On the scale of $\pi$, define the six positive quantities
\begin{equation}
 p_j=\frac{8}{(4j+1)(4j+3)},\qquad 0\leq j\leq5.
\end{equation}
Each $p_j$ is computed using two successive divisions, first by $4j+1$ and then by $4j+3$; no multiplication or precomputed reciprocal is required. The target is
\begin{equation}
 E_3=\frac{P-\sum_{j=0}^{5}p_j}{4}=E_1.
\end{equation}

Initialize the store with $P$, the constants 2, 4 and 8, and the six integers 3, 7, 11, 15, 19 and 23. The complementary denominators 1, 5, 9 and 13 are constructed by subtracting 2 from 3, 7, 11 and 15, respectively, in cards 1--4. Card 6 generates 17 by adding 2 to 15; card 10 generates 21 by subtracting 2 from 23. The twelve reciprocal-factor divisions are interleaved with these integer calculations and the accumulation of paired terms.

Specifically, cards 12, 17 and 20 accumulate the first four paired terms. Card 22 subtracts their sum from $P$; card 23 adds the final two paired terms; card 27 subtracts this remaining correction from the first discrepancy. Card 28 divides the resulting difference by 4. Thus the two Subtr Return cards are used as subtraction stages in computing the discrepancy, but their possible additional mechanical effects remain unmodelled. No test or convergence-controlled loop is implied.

Table \ref{tab:traceH3} gives the full trace. It uses every candidate operation card exactly once in ascending identifier order (1--23, 27, 28), including all 13 known divisions. The five additions consist of one denominator generation and four pair accumulations; the seven subtractions consist of five denominator generations and two discrepancy calculations. All three unknown cards receive the same tentative assignments as in H1 and H2. The final result is $E_3=0.02079747191561535516\ldots$, identical to $E_1$ in exact arithmetic.

The pairing is elementary algebra applied to a historically available series. We have found a mathematical construction that satisfies a stronger combinatorial constraint than H1 or H2, not documentary evidence that Babbage used this arrangement. The initial data, the unusual scheduling of denominator generation, the split discrepancy calculation and the assumed order have been selected retrospectively to test compatibility. In particular, the arithmetic compatibility cannot be used to establish the original order or the decoding of the three unknown cards. Independent identification of any of these cards, or recovery of an original sequence, could support or falsify this particular trace.

\subsection{H4: Wallis product implementation}

The Wallis product merits an explicit reconstruction because it is the mathematical example most directly associated with the $\pi$ number card in Menabrea's memoir \cite{Menabrea1842,MenabreaLovelace1843Sketch}. A six-factor truncation of Eq.~\eqref{eq:wallis} can be evaluated without multiplication by writing
\begin{align}
 W_0&=2,\\
 a_j&=4j^2,\quad b_j=a_j-1,\quad q_j=b_j/a_j,\\
 W_j&=W_{j-1}/q_j,\qquad j=1,\ldots,6,\\
 E_4&=(P-W_6)/4.
\end{align}
With the six squares $4,16,36,64,100,144$ preloaded, each factor requires one subtraction and two divisions. The final comparison and scaling require one subtraction and one division. The arithmetic trace H4a (Table \ref{tab:traceH4a}) gives
\begin{align}
 W_6&=3.02317019200136083253\ldots,\\
 E_4&=0.02960561539710810147\ldots .
\end{align}
This implementation requires 13 divisions, no additions and seven subtractions: 20 arithmetic steps. It can be mapped to all 13 division cards and the seven conditionally assigned subtraction cards, but leaves five candidate additions unused (cards 6, 12, 17, 20 and 23). In particular, three of those are positively assigned additions in Table \ref{tab:operations}. The construction does not explain the whole collection as a single unrolled program. This partial fit serves as a baseline for assessing whether the five additions can play a mathematically meaningful role.

A second version, H4b, exploits a simple recurrence for the squared numerators. Since
\begin{equation}
 a_{j+1}-a_j=4(j+1)^2-4j^2=8j+4,
\end{equation}
we initialize $a_1=4$ and preload the five first differences $12,\allowbreak20,\allowbreak28,\allowbreak36,\allowbreak44$. Five additions then generate $a_2,\ldots,a_6$. The remaining operations are the same as in H4a: six subtractions for the denominators, twelve divisions for the successive factors, and a final subtraction and division for the signed discrepancy. The resulting total is
\begin{equation}
 13\text{ divisions}+5\text{ additions}+7\text{ subtractions}=25.
\end{equation}
Table \ref{tab:traceH4b} gives the complete trace. It yields the same $W_6$ and $E_4$ as H4a and uses every candidate operation card under the adopted assignments, without the division-by-one convention of H1. The five first differences are hypothetical input data, not quantities inferred from the cards. Generating them dynamically from the constant second difference 8 would require four additional additions under this model.

This evaluation strategy is historically motivated by two independent observations: Menabrea explicitly uses the Wallis product when introducing a $\pi$ number card, and Babbage's surviving notations include the generation of polynomial tables by differences (BAB/L/008--010) and recurrent series (BAB/L/011--012, BAB/L/024). The use of these techniques in H4b is a new computational reconstruction, not an attested Babbage program. Like H1 and H2, H4b requires rearranging the recorded identifiers. Nevertheless, its exact arithmetic inventory and direct documentary connection make it an important alternative to H1--H3. Menabrea's actual use of the product is to explain the substitution of a stored constant, not to prescribe this finite approximation or discrepancy trace.

\subsection{A continued-fraction screening test}

The predominance of division also motivates considering continued fractions. Brouncker's formula for $4/\pi$, published by Wallis in 1656 \cite{BrounckerMacTutor}, is
\begin{equation}
 \frac4\pi=1+\cfrac{1^2}{2+\cfrac{3^2}{2+\cfrac{5^2}{2+\ddots}}}.
\end{equation}
For example, preloading eleven odd squares and starting with a terminal denominator of 2 gives a bottom-up calculation of eleven quotients and eleven additions (the outermost addition is to 1). Taking the reciprocal, dividing $P$ by 4, and subtracting the approximation yields 13 divisions, eleven additions and one subtraction. Although this also totals 25 arithmetic steps, it requires eleven additions, whereas at most six can be supplied by the three known additions and three unknown cards. It also cannot account for the identified subtraction cards under the straight-line model. We therefore do not develop this particular continued fraction as a full card mapping. This exclusion concerns only that implementation; it does not rule out other continued-fraction algorithms or card reuse.

\section{Comparison and discussion}

\begin{table}[htbp]
\centering
\small
\caption{Comparison of the four candidate implementations (including two Wallis variants). Subtr includes the conditional treatment of Subtr Return. Absolute discrepancies refer to the $\pi/4$ scale, relative to card 24.}
\label{tab:comparison}
\begin{tabularx}{\linewidth}{lrrrrXr}
\toprule
Model & Div & Add & Subtr & Steps & Identifier order & $|E|$ \\
\midrule
H1 Direct series & 13 & 5 & 7 & 25 & Rearranged & $2.08\cdot10^{-2}$ \\
H2 Split arctangent & 13 & 5 & 7 & 25 & Rearranged & $7.77\cdot10^{-6}$ \\
H3 Paired series & 13 & 5 & 7 & 25 & Preserved & $2.08\cdot10^{-2}$ \\
H4a Wallis (squares) & 13 & 0 & 7 & 20 & Partial & $2.96\cdot10^{-2}$ \\
H4b Wallis (differences) & 13 & 5 & 7 & 25 & Rearranged & $2.96\cdot10^{-2}$ \\
\bottomrule
\end{tabularx}
\end{table}

Table \ref{tab:comparison} distinguishes numerical accuracy from historical and arithmetic compatibility. H1 uses simple integer data and provides the most direct alternating-series demonstration. H2 uses an arctangent identity documented before 1840 and is more accurate for the chosen truncation, but depends on precomputed large denominators. H3 demonstrates that the observed identifier sequence can be respected by a rearrangement of the same Gregory--Leibniz computation and the generation of complementary denominators. Its agreement with the order is conditional on the correctness of that order and the three unresolved assignments. H4 follows Menabrea's historically documented mathematical example. Its preloaded-square variant H4a explains only part of the inventory, whereas H4b uses tabulated first differences to account for all 25 cards. H4b has the strongest direct documentary motivation for the choice of mathematical formula; H3 has the stronger conditional match to the recorded identifier order. None of these models directly demonstrates Babbage's intended computation.

The absence of positively identified multiplication cards is consistent with the proposed traces, but the absence of multiplication in a particular arithmetic sequence need not reflect an absence of multiplication in the original computation. Several of the reconstructions transfer multiplication into precomputed constants. Likewise, the discrepancy calculations in H1--H4 produce a number; they do not implement an automatic stopping criterion, threshold comparison, or branching unless additional control instructions are specified. The high-precision reference value is compatible with a demonstration of numerical accuracy, but also with an ordinary numerical input supplied for use in unrelated calculations.

There remain plausible non-algorithm-specific explanations: the cards could be a sample set demonstrating different operations, a fragment of a longer deck, or several separate examples brought to Turin for discussion. The absence of the variable cards makes it impossible to distinguish these explanations solely from arithmetic counts. No historical probability is assigned to the competing hypotheses; the available evidence does not justify numerical priors or likelihoods. The reconstructions instead specify the assumptions needed to make each hypothesis testable.

The most useful next steps are to establish the original order and completeness of the collection using accession records and the surviving physical arrangement; to examine BAB/R/012 and related archival papers; to verify the geometric decoding against contemporary technical drawings; and to resolve the three unidentified cards and the two Return operations. These investigations are independent of whether any of the proposed series proves to be the original algorithm.

\subsection{Historical significance}

Jacquard and other specialized mechanisms employed externally encoded instructions before the AE. The claim made here is narrower: the Turin artifacts are candidates for early physical representations of machine-readable instructions designed for a general-purpose programmable computing machine. They are not established to be a complete executable program, and the AE is not a stored-program computer in the later architectural sense. The operation cards constitute external control media. The Science Museum also holds surviving AE punched cards \cite{SMG_PunchedCards}; comparative dating and provenance are necessary before asserting historical priority. The significance of the Turin collection does not depend on proving that it was the earliest or that it represented any one of the reconstructions above.

\section{Conclusions}

This study has investigated the historical provenance and computational significance of a collection of 28 punched cards associated with Charles Babbage's visit to Turin in 1840. By examining the physical characteristics and perforation patterns of the surviving artifacts, we have proposed an interpretation of their arithmetic operation encoding and documented the presence of a number card representing the constant $\pi$ to 19 decimal places.

The distribution of the identified arithmetic instructions, particularly the predominance of division operations, provides a basis for investigating possible numerical procedures that the cards may have been intended to represent. Two implementations of the Gregory--Leibniz series, a split arctangent expansion, and a finite Wallis product evaluated using tabulated first differences exhibit a correspondence with the aggregate operation counts under explicitly stated assumptions. The paired Gregory--Leibniz trace additionally matches the recorded identifiers in ascending order, while the Wallis reconstruction has the closest documentary connection to Menabrea's discussion of a $\pi$ number card. These differences illustrate the need to distinguish arithmetic compatibility from direct historical evidence. The proposed interpretations are consistent with the broader mathematical and historical context of Babbage's discussions with Italian scientists, including Giovanni Plana and Luigi Federico Menabrea.

Nevertheless, the absence of the corresponding variable cards, uncertainty regarding the original ordering of the operation cards, and the incomplete identification of certain operations prevent a definitive reconstruction of the historical program. Alternative mathematical procedures, as well as the possibility that the artifacts constituted independent demonstrations of the Analytical Engine's capabilities, cannot presently be excluded.

Irrespective of their precise computational purpose, the Turin punched cards constitute historically significant material evidence of Babbage's efforts to encode mathematical operations in a form intended for automatic machine interpretation. Their association with the Analytical Engine and their attribution to 1840 make them potential candidates for some of the earliest surviving physical representations of machine-readable instructions designed for a general-purpose computing machine.

Future research should concentrate on establishing the original sequence of the cards, investigating additional archival sources, resolving the semantics of the unidentified and special arithmetic operations, and testing the proposed arithmetic traces through more detailed historically informed mechanical simulation.

\section*{Acknowledgments}

We want to thank Bruce Sterling for introducing us to Babbage's punch cards at the Academy of Sciences in Turin, for the helpful discussionsand for the review of this article. We also thank Elena Borgi from the Academy of Sciences in Turin for her support and for granting authorization to photograph the punch cards. Finally, we thank Gallo Laura from the Minister of Culture in Italy for the help in discovering the origin of the Jacquard portrait stored at the Castello of Agliè.

\printbibliography

\clearpage
\appendix
\section{Complete hypothetical arithmetic execution traces}
\label{app:traces}

The following tables are modern reconstructions inspired by the calculation notations of BAB/L and Menabrea's tables of operation and variable cards. They are not transcriptions of original manuscripts. All store columns $V_i$ are hypothetical. Each table lists every arithmetic step, including its assigned physical card identifier, operation, ordered operands, receiving column and resulting value. Operand columns are retained for subsequent use; fresh destinations avoid overwriting. A card marked $*$ has an unverified arithmetic assignment, and $-_{R}$ denotes Subtr Return modelled numerically as subtraction. Only the value $P$ is directly associated with a surviving number card (24); all other initial values are assumptions. Card 24 supplies $P$ prior to execution and is not included in the operation count. The blank cards are not executed.

To ensure reproducibility, the Python source code and the corresponding execution traces for all the proposed computational reconstructions are available in the following GitHub repository: \url{https://github.com/ezimuel/babbage-turin}.

Intermediate values are rounded to twelve decimal places for display only. All calculations, comparisons and assertions in the companion Python script use exact rational arithmetic. The accompanying CSV files contain the full rational results, decimal representations and descriptions of each step, together with the assumed input values. The traces specify arithmetic dataflow rather than the detailed machine-level variable-card sequence.

\subsection{H1: Direct Gregory--Leibniz series}

\textbf{Initial store.} $V_0=1$, $V_1=4$, $V_2=P$, and $V_{j+2}=2j+1$ for $j=1,\ldots,11$. $V_{14}=1$ is a second hypothetical copy of unity for the first division.

{\small
\setlength{\tabcolsep}{4pt}
\begin{longtable}{rrcllr}
\caption{H1: complete hypothetical arithmetic trace.}\label{tab:traceH1}\\
\toprule
Step & Card & Operation & Operand columns & Result column & Result value \\
\midrule
\endfirsthead
\multicolumn{6}{l}{\small Table \thetable\ (continued)} \\
\toprule
Step & Card & Operation & Operand columns & Result column & Result value \\
\midrule
\endhead
\midrule
\multicolumn{6}{r}{\small Continued on next page} \\
\endfoot
\bottomrule
\endlastfoot
1 & 5 & $\div$ & $V_{0}, V_{14}$ & $V_{20}$ & 1.000000000000 \\
2 & 7 & $\div$ & $V_{0}, V_{3}$ & $V_{21}$ & 0.333333333333 \\
3 & 1$^*$ & $-$ & $V_{20}, V_{21}$ & $V_{22}$ & 0.666666666667 \\
4 & 8 & $\div$ & $V_{0}, V_{4}$ & $V_{23}$ & 0.200000000000 \\
5 & 6 & $+$ & $V_{22}, V_{23}$ & $V_{24}$ & 0.866666666667 \\
6 & 9 & $\div$ & $V_{0}, V_{5}$ & $V_{25}$ & 0.142857142857 \\
7 & 2 & $-$ & $V_{24}, V_{25}$ & $V_{26}$ & 0.723809523810 \\
8 & 11 & $\div$ & $V_{0}, V_{6}$ & $V_{27}$ & 0.111111111111 \\
9 & 12 & $+$ & $V_{26}, V_{27}$ & $V_{28}$ & 0.834920634921 \\
10 & 13 & $\div$ & $V_{0}, V_{7}$ & $V_{29}$ & 0.090909090909 \\
11 & 3 & $-$ & $V_{28}, V_{29}$ & $V_{30}$ & 0.744011544012 \\
12 & 14 & $\div$ & $V_{0}, V_{8}$ & $V_{31}$ & 0.076923076923 \\
13 & 17$^*$ & $+$ & $V_{30}, V_{31}$ & $V_{32}$ & 0.820934620935 \\
14 & 15 & $\div$ & $V_{0}, V_{9}$ & $V_{33}$ & 0.066666666667 \\
15 & 4 & $-$ & $V_{32}, V_{33}$ & $V_{34}$ & 0.754267954268 \\
16 & 16 & $\div$ & $V_{0}, V_{10}$ & $V_{35}$ & 0.058823529412 \\
17 & 20 & $+$ & $V_{34}, V_{35}$ & $V_{36}$ & 0.813091483680 \\
18 & 18 & $\div$ & $V_{0}, V_{11}$ & $V_{37}$ & 0.052631578947 \\
19 & 10 & $-$ & $V_{36}, V_{37}$ & $V_{38}$ & 0.760459904732 \\
20 & 19 & $\div$ & $V_{0}, V_{12}$ & $V_{39}$ & 0.047619047619 \\
21 & 23$^*$ & $+$ & $V_{38}, V_{39}$ & $V_{40}$ & 0.808078952351 \\
22 & 21 & $\div$ & $V_{0}, V_{13}$ & $V_{41}$ & 0.043478260870 \\
23 & 22 & $-_{R}$ & $V_{40}, V_{41}$ & $V_{42}$ & 0.764600691482 \\
24 & 28 & $\div$ & $V_{2}, V_{1}$ & $V_{43}$ & 0.785398163397 \\
25 & 27 & $-_{R}$ & $V_{43}, V_{42}$ & $V_{44}$ & 0.020797471916 \\
\end{longtable}
}

\textbf{Final results.} $V_{42}=S_{12}$, $V_{43}=P/4$, and $V_{44}=E_1$.

\clearpage

\subsection{H2: Split arctangent series}

\textbf{Initial store.} $V_0=1$, $V_1=4$, $V_2=P$. The denominators in $V_3,\ldots,V_8$ are $2,\allowbreak24,\allowbreak160,\allowbreak896,\allowbreak4608,\allowbreak22528$, respectively. Those in $V_9,\ldots,V_{14}$ are $3,\allowbreak81,\allowbreak1215,\allowbreak15309,\allowbreak177147,\allowbreak1948617$, respectively.

{\small
\setlength{\tabcolsep}{4pt}
\begin{longtable}{rrcllr}
\caption{H2: complete hypothetical arithmetic trace.}\label{tab:traceH2}\\
\toprule
Step & Card & Operation & Operand columns & Result column & Result value \\
\midrule
\endfirsthead
\multicolumn{6}{l}{\small Table \thetable\ (continued)} \\
\toprule
Step & Card & Operation & Operand columns & Result column & Result value \\
\midrule
\endhead
\midrule
\multicolumn{6}{r}{\small Continued on next page} \\
\endfoot
\bottomrule
\endlastfoot
1 & 5 & $\div$ & $V_{0}, V_{3}$ & $V_{20}$ & 0.500000000000 \\
2 & 7 & $\div$ & $V_{0}, V_{4}$ & $V_{21}$ & 0.041666666667 \\
3 & 1$^*$ & $-$ & $V_{20}, V_{21}$ & $V_{22}$ & 0.458333333333 \\
4 & 8 & $\div$ & $V_{0}, V_{5}$ & $V_{23}$ & 0.006250000000 \\
5 & 6 & $+$ & $V_{22}, V_{23}$ & $V_{24}$ & 0.464583333333 \\
6 & 9 & $\div$ & $V_{0}, V_{6}$ & $V_{25}$ & 0.001116071429 \\
7 & 2 & $-$ & $V_{24}, V_{25}$ & $V_{26}$ & 0.463467261905 \\
8 & 11 & $\div$ & $V_{0}, V_{7}$ & $V_{27}$ & 0.000217013889 \\
9 & 12 & $+$ & $V_{26}, V_{27}$ & $V_{28}$ & 0.463684275794 \\
10 & 13 & $\div$ & $V_{0}, V_{8}$ & $V_{29}$ & 0.000044389205 \\
11 & 3 & $-$ & $V_{28}, V_{29}$ & $V_{30}$ & 0.463639886589 \\
12 & 14 & $\div$ & $V_{0}, V_{9}$ & $V_{31}$ & 0.333333333333 \\
13 & 15 & $\div$ & $V_{0}, V_{10}$ & $V_{32}$ & 0.012345679012 \\
14 & 4 & $-$ & $V_{31}, V_{32}$ & $V_{33}$ & 0.320987654321 \\
15 & 16 & $\div$ & $V_{0}, V_{11}$ & $V_{34}$ & 0.000823045267 \\
16 & 17$^*$ & $+$ & $V_{33}, V_{34}$ & $V_{35}$ & 0.321810699588 \\
17 & 18 & $\div$ & $V_{0}, V_{12}$ & $V_{36}$ & 0.000065321053 \\
18 & 10 & $-$ & $V_{35}, V_{36}$ & $V_{37}$ & 0.321745378536 \\
19 & 19 & $\div$ & $V_{0}, V_{13}$ & $V_{38}$ & 0.000005645029 \\
20 & 20 & $+$ & $V_{37}, V_{38}$ & $V_{39}$ & 0.321751023565 \\
21 & 21 & $\div$ & $V_{0}, V_{14}$ & $V_{40}$ & 0.000000513184 \\
22 & 22 & $-_{R}$ & $V_{39}, V_{40}$ & $V_{41}$ & 0.321750510380 \\
23 & 23$^*$ & $+$ & $V_{30}, V_{41}$ & $V_{42}$ & 0.785390396969 \\
24 & 28 & $\div$ & $V_{2}, V_{1}$ & $V_{43}$ & 0.785398163397 \\
25 & 27 & $-_{R}$ & $V_{43}, V_{42}$ & $V_{44}$ & 0.000007766428 \\
\end{longtable}
}

\textbf{Final results.} $V_{42}=T_{12}$, $V_{43}=P/4$, and $V_{44}=E_2$.

\clearpage

\subsection{H3: Paired Gregory--Leibniz series in recorded identifier order}

\textbf{Initial store.} $V_0=2$, $V_1=4$, $V_2=8$, $V_3=P$, and $V_{j+4}=4j+3$ for $j=0,\ldots,5$. The complementary denominators are generated during execution.

{\small
\setlength{\tabcolsep}{4pt}
\begin{longtable}{rrcllr}
\caption{H3: complete hypothetical arithmetic trace.}\label{tab:traceH3}\\
\toprule
Step & Card & Operation & Operand columns & Result column & Result value \\
\midrule
\endfirsthead
\multicolumn{6}{l}{\small Table \thetable\ (continued)} \\
\toprule
Step & Card & Operation & Operand columns & Result column & Result value \\
\midrule
\endhead
\midrule
\multicolumn{6}{r}{\small Continued on next page} \\
\endfoot
\bottomrule
\endlastfoot
1 & 1$^*$ & $-$ & $V_{4}, V_{0}$ & $V_{20}$ & 1.000000000000 \\
2 & 2 & $-$ & $V_{5}, V_{0}$ & $V_{21}$ & 5.000000000000 \\
3 & 3 & $-$ & $V_{6}, V_{0}$ & $V_{22}$ & 9.000000000000 \\
4 & 4 & $-$ & $V_{7}, V_{0}$ & $V_{23}$ & 13.000000000000 \\
5 & 5 & $\div$ & $V_{2}, V_{20}$ & $V_{24}$ & 8.000000000000 \\
6 & 6 & $+$ & $V_{7}, V_{0}$ & $V_{25}$ & 17.000000000000 \\
7 & 7 & $\div$ & $V_{24}, V_{4}$ & $V_{26}$ & 2.666666666667 \\
8 & 8 & $\div$ & $V_{2}, V_{21}$ & $V_{27}$ & 1.600000000000 \\
9 & 9 & $\div$ & $V_{27}, V_{5}$ & $V_{28}$ & 0.228571428571 \\
10 & 10 & $-$ & $V_{9}, V_{0}$ & $V_{29}$ & 21.000000000000 \\
11 & 11 & $\div$ & $V_{2}, V_{22}$ & $V_{30}$ & 0.888888888889 \\
12 & 12 & $+$ & $V_{26}, V_{28}$ & $V_{31}$ & 2.895238095238 \\
13 & 13 & $\div$ & $V_{30}, V_{6}$ & $V_{32}$ & 0.080808080808 \\
14 & 14 & $\div$ & $V_{2}, V_{23}$ & $V_{33}$ & 0.615384615385 \\
15 & 15 & $\div$ & $V_{33}, V_{7}$ & $V_{34}$ & 0.041025641026 \\
16 & 16 & $\div$ & $V_{2}, V_{25}$ & $V_{35}$ & 0.470588235294 \\
17 & 17$^*$ & $+$ & $V_{31}, V_{32}$ & $V_{36}$ & 2.976046176046 \\
18 & 18 & $\div$ & $V_{35}, V_{8}$ & $V_{37}$ & 0.024767801858 \\
19 & 19 & $\div$ & $V_{2}, V_{29}$ & $V_{38}$ & 0.380952380952 \\
20 & 20 & $+$ & $V_{36}, V_{34}$ & $V_{39}$ & 3.017071817072 \\
21 & 21 & $\div$ & $V_{38}, V_{9}$ & $V_{40}$ & 0.016563146998 \\
22 & 22 & $-_{R}$ & $V_{3}, V_{39}$ & $V_{41}$ & 0.124520836518 \\
23 & 23$^*$ & $+$ & $V_{37}, V_{40}$ & $V_{42}$ & 0.041330948856 \\
24 & 27 & $-_{R}$ & $V_{41}, V_{42}$ & $V_{43}$ & 0.083189887662 \\
25 & 28 & $\div$ & $V_{43}, V_{1}$ & $V_{44}$ & 0.020797471916 \\
\end{longtable}
}

\textbf{Final results.} $V_{42}$ contains the last two paired terms summed, $V_{43}=P-4S_{12}$, and $V_{44}=E_3$. The full partial sum need not be explicitly stored.

\clearpage

\subsection{H4a: Wallis product with preloaded squares (partial inventory)}

\textbf{Initial store.} $V_0=2$, $V_1=1$, $V_2=4$, $V_3=P$, and $V_{j+3}=4j^2$ for $j=1,\ldots,6$. The six squares are supplied as initial data.

{\small
\setlength{\tabcolsep}{4pt}
\begin{longtable}{rrcllr}
\caption{H4a: complete hypothetical arithmetic trace.}\label{tab:traceH4a}\\
\toprule
Step & Card & Operation & Operand columns & Result column & Result value \\
\midrule
\endfirsthead
\multicolumn{6}{l}{\small Table \thetable\ (continued)} \\
\toprule
Step & Card & Operation & Operand columns & Result column & Result value \\
\midrule
\endhead
\midrule
\multicolumn{6}{r}{\small Continued on next page} \\
\endfoot
\bottomrule
\endlastfoot
1 & 1$^*$ & $-$ & $V_{4}, V_{1}$ & $V_{20}$ & 3.000000000000 \\
2 & 5 & $\div$ & $V_{20}, V_{4}$ & $V_{21}$ & 0.750000000000 \\
3 & 7 & $\div$ & $V_{0}, V_{21}$ & $V_{22}$ & 2.666666666667 \\
4 & 2 & $-$ & $V_{5}, V_{1}$ & $V_{23}$ & 15.000000000000 \\
5 & 8 & $\div$ & $V_{23}, V_{5}$ & $V_{24}$ & 0.937500000000 \\
6 & 9 & $\div$ & $V_{22}, V_{24}$ & $V_{25}$ & 2.844444444444 \\
7 & 3 & $-$ & $V_{6}, V_{1}$ & $V_{26}$ & 35.000000000000 \\
8 & 11 & $\div$ & $V_{26}, V_{6}$ & $V_{27}$ & 0.972222222222 \\
9 & 13 & $\div$ & $V_{25}, V_{27}$ & $V_{28}$ & 2.925714285714 \\
10 & 4 & $-$ & $V_{7}, V_{1}$ & $V_{29}$ & 63.000000000000 \\
11 & 14 & $\div$ & $V_{29}, V_{7}$ & $V_{30}$ & 0.984375000000 \\
12 & 15 & $\div$ & $V_{28}, V_{30}$ & $V_{31}$ & 2.972154195011 \\
13 & 10 & $-$ & $V_{8}, V_{1}$ & $V_{32}$ & 99.000000000000 \\
14 & 16 & $\div$ & $V_{32}, V_{8}$ & $V_{33}$ & 0.990000000000 \\
15 & 18 & $\div$ & $V_{31}, V_{33}$ & $V_{34}$ & 3.002175954557 \\
16 & 22 & $-_{R}$ & $V_{9}, V_{1}$ & $V_{35}$ & 143.000000000000 \\
17 & 19 & $\div$ & $V_{35}, V_{9}$ & $V_{36}$ & 0.993055555556 \\
18 & 21 & $\div$ & $V_{34}, V_{36}$ & $V_{37}$ & 3.023170192001 \\
19 & 27 & $-_{R}$ & $V_{3}, V_{37}$ & $V_{38}$ & 0.118422461588 \\
20 & 28 & $\div$ & $V_{38}, V_{2}$ & $V_{39}$ & 0.029605615397 \\
\end{longtable}
}

\textbf{Final results.} $V_{37}=W_6$, $V_{38}=P-W_6$, and $V_{39}=E_4$. Cards 6, 12, 17, 20 and 23 are unused.

\clearpage
\subsection{H4b: Wallis product with tabulated first differences}

\textbf{Initial store.} $V_0=2$, $V_1=1$, $V_2=4$, $V_3=P$, and $V_{j+2}=8j-4$ for $j=2,\ldots,6$. These last five columns contain 12, 20, 28, 36 and 44, respectively. All subsequent squares are generated by addition.

{\small
\setlength{\tabcolsep}{4pt}
\begin{longtable}{rrcllr}
\caption{H4b: complete hypothetical arithmetic trace.}\label{tab:traceH4b}\\
\toprule
Step & Card & Operation & Operand columns & Result column & Result value \\
\midrule
\endfirsthead
\multicolumn{6}{l}{\small Table \thetable\ (continued)} \\
\toprule
Step & Card & Operation & Operand columns & Result column & Result value \\
\midrule
\endhead
\midrule
\multicolumn{6}{r}{\small Continued on next page} \\
\endfoot
\bottomrule
\endlastfoot
1 & 1$^*$ & $-$ & $V_{2}, V_{1}$ & $V_{20}$ & 3.000000000000 \\
2 & 5 & $\div$ & $V_{20}, V_{2}$ & $V_{21}$ & 0.750000000000 \\
3 & 7 & $\div$ & $V_{0}, V_{21}$ & $V_{22}$ & 2.666666666667 \\
4 & 6 & $+$ & $V_{2}, V_{4}$ & $V_{23}$ & 16.000000000000 \\
5 & 2 & $-$ & $V_{23}, V_{1}$ & $V_{24}$ & 15.000000000000 \\
6 & 8 & $\div$ & $V_{24}, V_{23}$ & $V_{25}$ & 0.937500000000 \\
7 & 9 & $\div$ & $V_{22}, V_{25}$ & $V_{26}$ & 2.844444444444 \\
8 & 12 & $+$ & $V_{23}, V_{5}$ & $V_{27}$ & 36.000000000000 \\
9 & 3 & $-$ & $V_{27}, V_{1}$ & $V_{28}$ & 35.000000000000 \\
10 & 11 & $\div$ & $V_{28}, V_{27}$ & $V_{29}$ & 0.972222222222 \\
11 & 13 & $\div$ & $V_{26}, V_{29}$ & $V_{30}$ & 2.925714285714 \\
12 & 17$^*$ & $+$ & $V_{27}, V_{6}$ & $V_{31}$ & 64.000000000000 \\
13 & 4 & $-$ & $V_{31}, V_{1}$ & $V_{32}$ & 63.000000000000 \\
14 & 14 & $\div$ & $V_{32}, V_{31}$ & $V_{33}$ & 0.984375000000 \\
15 & 15 & $\div$ & $V_{30}, V_{33}$ & $V_{34}$ & 2.972154195011 \\
16 & 20 & $+$ & $V_{31}, V_{7}$ & $V_{35}$ & 100.000000000000 \\
17 & 10 & $-$ & $V_{35}, V_{1}$ & $V_{36}$ & 99.000000000000 \\
18 & 16 & $\div$ & $V_{36}, V_{35}$ & $V_{37}$ & 0.990000000000 \\
19 & 18 & $\div$ & $V_{34}, V_{37}$ & $V_{38}$ & 3.002175954557 \\
20 & 23$^*$ & $+$ & $V_{35}, V_{8}$ & $V_{39}$ & 144.000000000000 \\
21 & 22 & $-_{R}$ & $V_{39}, V_{1}$ & $V_{40}$ & 143.000000000000 \\
22 & 19 & $\div$ & $V_{40}, V_{39}$ & $V_{41}$ & 0.993055555556 \\
23 & 21 & $\div$ & $V_{38}, V_{41}$ & $V_{42}$ & 3.023170192001 \\
24 & 27 & $-_{R}$ & $V_{3}, V_{42}$ & $V_{43}$ & 0.118422461588 \\
25 & 28 & $\div$ & $V_{43}, V_{2}$ & $V_{44}$ & 0.029605615397 \\
\end{longtable}
}

\textbf{Final results.} $V_{42}=W_6$, $V_{43}=P-W_6$, and $V_{44}=E_4$. Every candidate operation card is assigned exactly once.

\end{document}